\documentclass[twocolumn, trackchanges]{aastex701}

\usepackage{enumitem}
\definecolor{trackchange}{rgb}{0,0,0}
\makeatletter
\def\tagE@{E}
\long\def\xadded[#1]#2{\def\tag@{#1}\ifx\tag@\tagE@ #2\else\iftrack{\bfseries\boldmath #2}\else #2\fi\fi}
\long\def\yadded#1{\iftrack{\bfseries\boldmath #1}\else #1\fi}
\makeatother

\begin{document}

\title{A pair of inflated super-Earths librating near the 5:4 mean motion resonance in the TOI-4647 system}

\correspondingauthor{Su Wang}
\email[show]{wangsu@pmo.ac.cn}

\correspondingauthor{Jianghui Ji}
\email[show]{jijh@pmo.ac.cn}

\author[0009-0002-5507-4763]{Jiaei Tian}
\affiliation{CAS Key Laboratory of Planetary Sciences, Purple Mountain Observatory, Chinese Academy of Sciences, Nanjing 210008, China}
\affiliation{School of Astronomy and Space Science, University of Science and Technology of China, Hefei 230026, China}
\email{jetian@pmo.ac.cn}  

\author[0009-0001-0885-4903]{Jiajun Zhu}
\affiliation{CAS Key Laboratory of Planetary Sciences, Purple Mountain Observatory, Chinese Academy of Sciences, Nanjing 210008, China}
\affiliation{School of Astronomy and Space Science, University of Science and Technology of China, Hefei 230026, China}
\email{jjzhu@pmo.ac.cn}

\author[0000-0002-4859-259X]{Su Wang}
\affiliation{CAS Key Laboratory of Planetary Sciences, Purple Mountain Observatory, Chinese Academy of Sciences, Nanjing 210008, China}
\affiliation{School of Astronomy and Space Science, University of Science and Technology of China, Hefei 230026, China}
\email{wangsu@pmo.ac.cn}

\author[0000-0003-3015-6455]{Mu-Tian Wang}
\affiliation{School of Astronomy and Space Science, Nanjing University, Nanjing 210023, China}
\affiliation{Key Laboratory of Modern Astronomy and Astrophysics, Ministry of Education, Nanjing University, Nanjing 210023, China}
\email{mutianwang@smail.nju.edu.cn}

\author[0000-0001-8162-3485]{Yao Dong}
\affiliation{CAS Key Laboratory of Planetary Sciences, Purple Mountain Observatory, Chinese Academy of Sciences, Nanjing 210008, China}
\affiliation{School of Astronomy and Space Science, University of Science and Technology of China, Hefei 230026, China}
\email{dongyao@pmo.ac.cn}

\author[0009-0009-4607-1254]{Gang Bao}
\affiliation{CAS Key Laboratory of Planetary Sciences, Purple Mountain Observatory, Chinese Academy of Sciences, Nanjing 210008, China}
\affiliation{School of Astronomy and Space Science, University of Science and Technology of China, Hefei 230026, China}
\email{baogang@pmo.ac.cn}

\author[0000-0001-5466-4628]{Douglas N. C. Lin}
\affiliation{Department of Astronomy and Astrophysics, University of California, Santa Cruz, CA 95064, USA}
\affiliation{Institute for Advanced Studies, Tsinghua University, Beijing 100086, China}
\email{lin@ucolick.org}

\author[0000-0002-9260-1537]{Jianghui Ji}
\affiliation{CAS Key Laboratory of Planetary Sciences, Purple Mountain Observatory, Chinese Academy of Sciences, Nanjing 210008, China}
\affiliation{School of Astronomy and Space Science, University of Science and Technology of China, Hefei 230026, China}
\email{jijh@pmo.ac.cn}

\begin{abstract}

We report the discovery of two super-Earths orbiting the Sun-like star TOI-4647 (TIC 303204165), which form the first planet pair near the 5:4 mean motion resonance (MMR) identified by the Transiting Exoplanet Survey Satellite (TESS). The orbital periods of two super-Earths are 8.83 and 11.07 days, respectively.
Multi-sector photometry from TESS reveals significant and robustly anti-correlated transit timing variations (TTVs),
providing strong evidence of mutual gravitational perturbations and enabling dynamical mass measurements of $M_b = 2.53^{+0.56}_{-0.52}\,M_{\oplus}$ and $M_c = 3.97^{+0.92}_{-0.85}\,M_{\oplus}$. Dynamical modeling further indicates small but significant non-zero free eccentricities of two super-Earths. 
Although the conventional resonant angles derived from the first fundamental model exhibit circulation, a composite resonant angle associated with the second fundamental model of MMR librates robustly 
about an off-origin center.
Given the relative youth of the system ($\sim400$ Myr), the remarkably low bulk densities of both planets suggest primordial hydrogen-dominated envelopes. These properties favor a formation scenario in which two planets formed beyond the snow line and subsequently migrated inward to their current positions. TOI-4647 therefore provides a rare opportunity to probe the dynamical evolution of compact planetary systems near MMR configuration and to shed light on their migration and atmospheric evolution history. 
\end{abstract}

\setcounter{footnote}{0}


\section{Introduction}

Although first-order mean motion resonances (MMRs) such as 2:1 and 3:2 MMRs are frequently observed in systems discovered by the Kepler and TESS missions, more compact configurations, specifically the 5:4 MMR, remain exceedingly rare, representing $\sim1\%$ of the known adjacent planetary pairs \citep{fabrycky2014architecture} (see also Figure~\ref{fig:res_distribution}). 
To date, only a handful of systems (approximately 16 pairs) have been identified lying near or within a 5:4 MMR (Figure~\ref{fig:54res}). 
The scarcity of such closely spaced 5:4 MMR configurations challenges classical orbital migration theories while providing important constraints on the timescales of planet formation and migration, as well as on the dynamical stability of compact planetary systems.
Moreover, resonant planetary systems may undergo long-term evolution away from exact commensurability owing to dissipative and secular processes, leading to transitional dynamical states between resonant and near-resonant configurations \citep{delisle2014resonance}.

Transit Timing Variations (TTVs) have emerged as a robust diagnostic for characterizing small, dynamically active planets, particularly around stars that are near first-order MMR or too faint for high-precision radial velocity (RV) follow-up. 
A solitary planet follows a strictly periodic Keplerian orbit, whereas the presence of a second planet induces mutual gravitational perturbations, resulting in measurable deviations from a linear ephemeris \citep{miralda2002orbital, agol2005detecting, holman2005use}. 
These timing variation signals are significantly amplified when the planetary pair lies in or near first-order MMRs \citep{hadden2016numerical}. 
By quantifying these deviations, TTVs facilitate the direct determination of planetary masses and eccentricities \citep{lithwick2012extracting, agol2005detecting, deck2015measurement}. 

Furthermore, a key signature of resonant interactions is the strong anti-correlation between the TTV signals of the two planets, 
a phenomenon fundamentally driven by the periodic exchange of energy and angular momentum between the planetary pair \citep{agol2017transit, nesvorny2016dynamics}. 
Because these coherent anti-phase patterns are readily distinguishable from stochastic astrophysical noise or instrumental systematics, TTVs serve as a definitive tool for planetary validation and confirmation. 
This methodology was pioneered on a population-wide scale by former research during the Kepler era to confirm hundreds of multi-planet systems \citep{ford2012transit, fabrycky2012transit}.
In this paper, we report the confirmation of the TOI-4647 system (TIC 303204165), which consists of two super-Earths orbiting a Sun-like star near a 5:4 MMR. 

The paper is organized as follows: 
In Section 2, we briefly describe the data and method. 
Section 3 presents our fitting results and derived information. 
In Section 4, we discuss the dynamical state obtained from TTV fitting, the formation history of the system, and the planetary composition. 
Finally, we summarize our conclusions in Section 5.

\section{Method}

\subsection{Data Acquisition and Photometry}
We analyzed 2-minute cadence PDCSAP light curves from \textit{TESS} Sectors 42, 43, 57, 70, and 84. 
Data were retrieved using \texttt{Lightkurve} \citep{2018ascl.soft12013L} and processed through a global detrending pipeline using a biweight filter in \texttt{wotan} \citep{2019AJ....158..143H}. 
Periodic signals were identified via the \textit{Transit Least Squares} algorithm \citep{2019A&A...623A..39H}, which revealed two candidates near a 5:4 MMR.

Because the TTVs prevent the transit mid-times from being predicted with a linear ephemeris,
we adopted an iterative fitting procedure \citep{ford2012transit}.
The transit templates were established by fitting the phase-folded data with a quadratic limb-darkening \texttt{batman} model \citep{kreidberg2015batman}.
With the two planetary transit templates, we performed individual transit fitting on the PDCSAP to obtain the mid-time of each transit.   
Then TTV fitting was performed by the symplectic integrator \texttt{ttvfast} \citep{deck2014ttvfast}.

To evaluate the uncertainty of parameters of above fitting, we adopt the MCMC method to obtain posterior distribution with package \texttt{emcee}.
We also applied informative priors on transit and TTV fitting (see \ref{sec:transit_fit} and \ref{sec:ttv_fit} in appendix for details).
For the planet masses, we adopted log-Gaussian priors and tested a uniform prior whose lower bound of $1\,M_\oplus$ is physically motivated: less massive planets would be expected to lose their H/He envelopes to photoevaporation, and to evolve too slowly under tides to reach the observed offset from resonance, within the age of the system (see Table~\ref{tab:ttv} and Figure~\ref{fig:mass_distribution}).
We assess whether the results have converged based on the autocorrelation time obtained from MCMC fitting.
\section{Results}
\begin{figure}[ht!]
    \centering
    \epsscale{1.2}
    \plotone{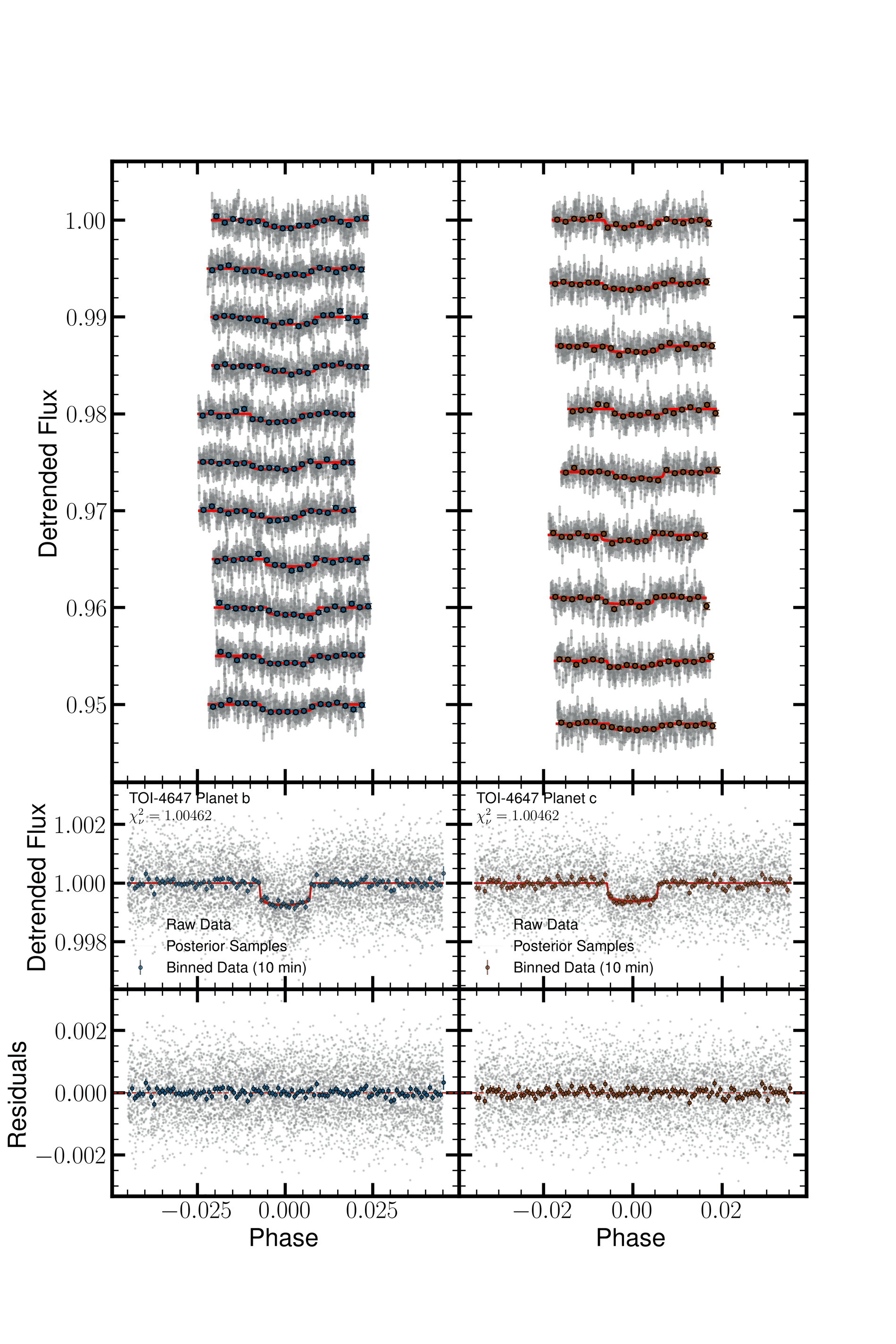}
    \caption{Lightcurve fit for TOI-4647.01 (left panels) and TOI-4647.02 (right panels).
    The top panels show the detrended light curves for each individual transit event.
    The middle panels show the best-fit transit model overlaid on the detrended light curves.
    The bottom panels show the residuals after subtracting the best-fit transit model.}
    \label{fig:lightcurve_fit}
\end{figure}

In this section, we present the results of the transit and TTV analyses described in Section~2. 
The prior configurations and posterior results of the transit and TTV fits are summarized in Tables~\ref{tab:transit} and \ref{tab:ttv}, respectively. 
The transit fit constrains the radius ratios, impact parameters and transit durations of both planets, and the resulting transit models are compared with the data in Figure~\ref{fig:lightcurve_fit}. 
Using these transit templates, we measured the mid-times of the individual transits. 
From the mean periods we first quantify the offset of the planet pair from the 5:4 commensurability (Section~\ref{sec:offset}), and we then model the TTVs dynamically (Section~\ref{sec:ttv_analysis}).

\begin{deluxetable*}{llcc}
\tablecaption{Prior and Posterior Values for the Transit Model Parameters}
\tablewidth{0pt}
\tablehead{
\colhead{Parameter} & \colhead{Symbol} & \colhead{Prior\tablenotemark{a}} & \colhead{Posterior (Median $\pm 1\sigma$)}
}
\startdata
\sidehead{\textbf{Stellar Parameters}}
Stellar Density & $\rho_{\star}$ ($g/cm^3$)& $\mathcal{N}(1.714194, 0.408435)$ & $1.89^{+0.32}_{-0.34}$ \\
Limb-darkening Parameter 1 & $q_1$ & $\mathcal{U}(0, 1)$ & $0.22^{+0.19}_{-0.12}$ \\
Limb-darkening Parameter 2 & $q_2$ & $\mathcal{U}(0, 1)$ & $0.30^{+0.34}_{-0.22}$ \\
\hline
\sidehead{\textbf{Planet b}}
Planet-to-star Radius Ratio  & $R_{b}/R_{\star}$ & $\mathcal{U}(0.01, 0.05)$ & $0.02578^{+0.00063}_{-0.00060}$ \\
Impact Parameter & $b_b$ & $\mathcal{U}(0, 1)$ & $0.36^{+0.17}_{-0.21}$ \\
$\sqrt{e} \cos \omega$ & $k_b$ & $\mathcal{U}(-1, 1)$ & $0.01^{+0.29}_{-0.28}$ \\
$\sqrt{e} \sin \omega$ & $h_b$ & $\mathcal{U}(-1, 1)$ & $0.05^{+0.19}_{-0.20}$ \\
Photometric Jitter & $s_b$ & $\mathcal{J}(-6, -1)$ & $ 1.3^{+5.4}_{-1.1} \times 10^{-5}$ \\
\hline
\sidehead{\textbf{Planet c}}
Planet-to-star Radius Ratio & $R_{c}/R_{\star}$ & $\mathcal{U}(0.01, 0.05)$ & $0.02377^{+0.00074}_{-0.00072}$ \\
Impact Parameter & $b_c$ & $\mathcal{U}(0, 1)$ & $0.50^{+0.14}_{-0.27}$ \\
$\sqrt{e} \cos \omega$ & $k_c$ & $\mathcal{U}(-1, 1)$ & $0.03^{+0.33}_{-0.32}$ \\
$\sqrt{e} \sin \omega$ & $h_c$ & $\mathcal{U}(-1, 1)$ & $0.11^{+0.23}_{-0.26}$ \\
Photometric Jitter & $s_c$ & $\mathcal{J}(-6, -1)$ & $7.4^{+22.7}_{-5.5} \times 10^{-6}$ \\
\hline
\sidehead{\textbf{Derived Parameters}}
Limb-darkening Coefficients 1 & $u_1$ & --- & $0.27^{+0.23}_{-0.18}$ \\
Limb-darkening Coefficients 2 & $u_2$ & --- & $0.17^{+0.29}_{-0.27}$ \\
Eccentricity & $e_b$ & --- & $0.087^{+0.127}_{-0.067}$ \\
Argument of Periastron & $\omega_b$ ($^{\circ}$)& --- &  $152^{+149}_{-113}$ \\
Semi-major Axis Ratio & $a_b/R_{\star}$ & --- & $19.84^{+1.05}_{-1.26}$ \\
Inclination & $i(^{\circ})$ & --- &$88.93^{+0.62}_{-0.51}$ \\
Transit Duration & $T_{14b}(hr)$ & --- & $3.160\pm{0.037}$ \\
Eccentricity & $e_c$ & --- & $0.14^{+0.14}_{-0.10}$ \\
Argument of Periastron & $\omega_c$ ($^{\circ}$)& --- &  $133^{+162}_{-95}$ \\
Semi-major Axis Ratio & $a_c/R_{\star}$ & --- & $23.06^{+1.22}_{-1.47}$ \\
Inclination & $i(^{\circ})$ & --- & $88.70^{+0.59}_{-0.34}$ \\
Transit Duration & $T_{14c}$ ($hr$) & --- & $3.093^{+0.057}_{-0.050}$ \\
\enddata
\tablenotetext{a}{$\mathcal{N}(\mu, \sigma)$ denotes a Gaussian prior with mean $\mu$ and standard deviation $\sigma$. 
$\mathcal{U}(a, b)$ denotes a Uniform prior between $a$ and $b$. 
$\mathcal{J}$ denotes a Jeffreys (Log-Uniform) prior.}
\tablecomments{The posterior values represent the 50th percentile and the 16.0 and 84.0 percentiles of the marginal posterior distributions. In addition to the bounds listed, a Beta prior with $\alpha=0.867$ and $\beta=3.03$ \citep{kipping2013parametrizing} was applied to $e_b$ and $e_c$.}
\label{tab:transit}
\end{deluxetable*}

\subsection{Resonance Offset}
\label{sec:offset}

Based on template derived from Table \ref{tab:transit}, we measured the mid-time of individual transit event
and found that there are significant TTVs ($\sim 30 $ min) in TOI-4647 (Figure \ref{fig:lightcurve_fit}).
The periods of TOI-4647 b and c are $8.834193\pm 0.000020$ and $11.070083\pm0.000034$ days, which is calculated with linear model fitting, placing the planet pair in a near 5:4 MMR. 
For first-order resonances, the degree of proximity to exact commensurability can be quantified by the dimensionless parameter $\Delta$ \citep{lithwick2012extracting, hadden2016numerical}, which is defined as:

\begin{equation}
\Delta = \frac{P_{\rm outer}}{P_{\rm inner}}\frac{j-1}{j}-1,
\label{eq:Delta}
\end{equation}
where $P_{outer}$ and $P_{inner}$ are the orbital periods of the outer and inner planets, respectively, 
and $j = 5$ for the 5:4 MMR. For the TOI-4647 system, we derive a proximity to the resonance of $\Delta \approx 0.25\%$, suggesting that the planet pair lies extremely close to exact commensurability. 

While $\Delta$ provides a direct measure of the physical distance from a specific resonance, a more generalized statistical metric is required to evaluate its significance within the broader exoplanet population. 
To this end, we utilize the $\zeta$ statistic, which normalizes the proximity to any first-order resonance.
$\zeta$ is defined as \citep{fabrycky2014architecture}:
\begin{equation}
    \zeta_{n, j}=(n+1)\left(\frac{j}{\mathcal{P}-1}-\text { Round }\left[\frac{j}{\mathcal{P}-1}\right]\right),
    \label{eq:zeta}
\end{equation}
where $\mathcal{P}$ is the period ratio between the two planets (always greater than unity), $j$ is the MMR order, and $n$ is the number of resonance orders that are simultaneously being considered.
Here, $\zeta=-0.098$ for TOI-4647 b and c, making them the first planet pair near the 5:4 MMR identified in the \textit{TESS} sample.

\subsection{TTV Analysis}
\label{sec:ttv_analysis}

\begin{figure}[ht!]
    \plotone{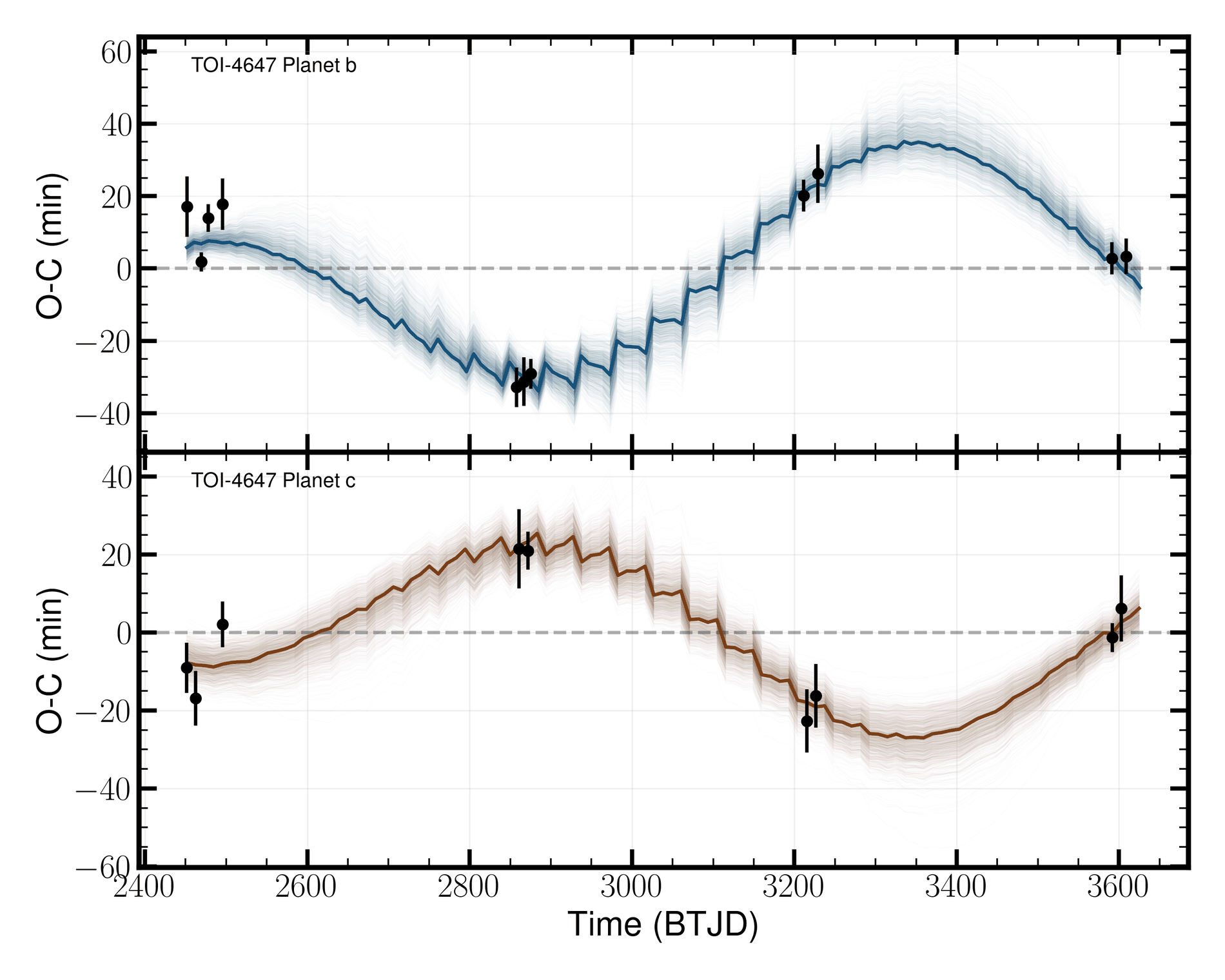}
    \caption{The overplot of best fit model (the highest opacity curve) and 1000 samples (the lower opacity curve) from TTV fitting posterior distribution.
    Data points marked with black error bars represent observed data and curve represent fitting model.}
    \label{fig:ttv}
\end{figure}

Figure \ref{fig:ttv} displays the best-fit TTV models for both planets, with 1,000 representative samples from the posterior overlaid to illustrate the range of dynamical solutions and the corresponding prior and posterior are listed in Table \ref{tab:ttv}.
The model shows that TTVs are expected to have a characteristic sawtooth profile called "chopping" signals, which could be characterised by planetary mass.
This is a signal reflecting reactions when the pair conjuncts, especially for a compact configuration \citep{vokrouhlicky2014transit}.

Given the mean periods of TOI-4647 b and c, we further estimated the theoretical dynamical timescales for the TOI-4647 system to distinguish between an exact MMR state and a near-MMR state. 
For a planetary pair trapped in an exact resonance, the libration period is expected to be \citep{lithwick2012extracting, nesvorny2016dynamics}:
\begin{equation}
P_{lib} \simeq \frac{P_{1}+P_{2}}{2} \frac{P_{\tau}}{2 \pi}\left(\frac{m_{1}+m_{2}}{M_{\star}}\right)^{-2 / 3}\left[\frac{3}{2} j(j-1)\left|f\right| g\right]^{-1 / 3},
\label{eq:P_lib}
\end{equation}
where $P_{\tau}$ is the dimensionless periodic timescale, and $f$ and $g$ are the coefficients of the first-order resonant terms of the disturbing function for the inner and outer planets ($f_{27}$ and $f_{31}$ in \citealt{murray1999solar}; see Equation~(\ref{eq:complex_Z})).
Alternatively, for systems lying just outside of commensurability, the TTV signal is dominated by the super-period, defined as:
\begin{equation}
P_{super} = 1/|j/P_2 - (j-1)/P_1|.
\label{eq:P_sup}
\end{equation}
Our analytical calculations yielded $P_{super} = 894.19$ days and $P_{lib} = 785.19$ days substituted $j=5$.
To compare with our posterior solutions, we performed a Lomb-Scargle periodogram analysis \citep{lomb1976least, scargle1982studies} on the best-fit TTV model, identifying a dominant long-period modulation at $\sim 940$ days.
The close agreement between the measured TTV periodicity and the theoretical $P_{super}$, as opposed to the shorter $P_{lib}$, provides additional evidence that the TOI-4647 system lies in a near-MMR configuration rather than being within the exact MMR.

Because the TTV signal is primarily sensitive to the free part of the combined complex eccentricity \citep{lithwick2012extracting}, 
we calculated it from the posterior solutions to assess the significance of the planetary eccentricities in this compact configuration.
The combined complex eccentricity is defined as
\begin{equation}
\mathcal{Z} \equiv \frac{f z_b + g z_c}{\sqrt{f^{2} + g^{2}}},
\label{eq:complex_Z}
\end{equation}
where $z_{b/c}=e_{b/c}\exp(i\varpi_{b/c})$ are the complex eccentricities of planets b and c, and $f=-3.650$ and $g=4.084$ are the coefficients of the 5:4 MMR, which depend on the Laplace coefficients of $\alpha=(4/5)^{2/3}$ \citep{lithwick2012extracting}.
Near the resonance, each $z_{b/c}$ is the sum of a free part and a forced part, so that $\mathcal{Z}=\mathcal{Z}^{\rm free}+\mathcal{Z}^{\rm forced}$. 
We obtained $\mathcal{Z}^{\rm free}$ by subtracting the forced components \citep{lithwick2012extracting}, which is valid for TOI-4647 because the pair lies near the 5:4 MMR rather than being trapped in resonance.

Our TTV inversion indicates that the full two-dimensional posterior distribution of ($\Re(\mathcal{Z}^{\rm free}),\Im(\mathcal{Z}^{\rm free})$) excludes $\mathcal{Z}^{\rm free}=0$ at $3 \sigma$ level (Figure~\ref{fig:complex_Z}), 
providing evidence for a small but non-zero free eccentricity in the TOI-4647 system.
This result is broadly consistent with the population-level analysis of near-resonant Kepler planets \citep{hadden2017kepler, goldberg2023dynamics}.
The inferred eccentricities may be maintained either because tidal damping has not yet fully circularized the system or because resonant and secular interactions continuously replenish eccentricity, 
as expected for planets lying close to a first-order MMR.

\begin{deluxetable*}{llcc}
\tablecaption{Prior and Posterior Values for the TTV Model Parameters.}
\label{tab:ttv}
\tablewidth{0pt}
\tablehead{
\colhead{Parameter} & \colhead{Symbol} & \colhead{Prior} & \colhead{Posterior (Median $\pm 1\sigma$)}}
\startdata
Stellar Mass & $M_{\star} (M_{\odot})$ & $fixed (1.103)$ & --- \\
\hline
\sidehead{\textbf{Planet b}}
Logarithms of the ratio of planet and stellar mass & $\ln{M_b}/M_{\star}$ & $\mathcal{N}(-11.3,0.5)$\tablenotemark{a} & $-11.89^{+0.20}_{-0.23}$\\
Period & $P_b (day)$ & $\mathcal{U}(8.824,8.844)$ & $8.83618^{+0.00064}_{-0.00054}$\\
$\sqrt{e}\cos\omega$ & $k_b$ & $\mathcal{U}(-1.0,1.0)$ & $-0.007\pm{0.068}$\\
$\sqrt{e}\sin\omega$ & $h_b$ & $\mathcal{U}(-1.0,1.0)$ & $0.033^{+0.052}_{-0.086}$\\
Inclinations & $i_b (^{\circ})$ & $fixed$ (88.93)  & --- \\
Longitude of ascending node & $\Omega_b (^{\circ})$ & $fixed$ (0) & --- \\
Primary transit mid-time & $T_{0b} (BTJD)$ & $\mathcal{U}(2451.570,2451.590)$ & $2451.5724\pm{0.0014}$\\
\hline
\sidehead{\textbf{Planet c}}
Logarithms of the ratio of planet and stellar mass & $\ln{M_c}/M_{\star}$ & $\mathcal{N}(-11.4,0.5)$ &$-11.43^{+0.21}_{-0.24}$ \\
Period & $P_c (day)$ & $\mathcal{U}(11.060,11.080)$ & $11.06870^{+0.00040}_{-0.00047}$\\
$\sqrt{e}\cos\omega$ & $k_c$ & $\mathcal{U}(-1.0,1.0)$ & $0.0018^{+0.060}_{-0.070}$\\
$\sqrt{e}\sin\omega$ & $h_c$ & $\mathcal{U}(-1.0,1.0)$ & $-0.027^{+0.083}_{-0.049}$\\
Inclinations & $i_c (^{\circ})$ & $fixed$ (88.7)  & ---  \\
Longitude of ascending node & $\Omega_c (^{\circ})$ & $fixed$ (0) & --- \\
Primary transit mid-time & $T_{0c} (BTJD)$ & $\mathcal{U}(2451.348,2451.368)$ & $2451.3595\pm{0.0021}$\\
\hline
\sidehead{\textbf{Derived Parameters}}
Planet mass b & $M_b (M_{\oplus})$ & --- &$2.53^{+0.56}_{-0.52}$\\
Eccentricity b & $e_b$ & --- &$0.0066^{+0.0172}_{-0.0044}$\\
Argument of Periastron b & $\omega_b ({^{\circ}})$ & --- &$132^{+141}_{-71}$\\
Planet mass c & $M_c (M_{\oplus}) $ & --- &$3.97^{+0.92}_{-0.85}$\\
Eccentricity c & $e_c$ & --- &$0.0058^{+0.0152}_{-0.0038}$\\
Argument of Periastron c & $\omega_c (^{\circ})$ & --- & $230^{+76}_{-148}$\\
Combined eccentricity\tablenotemark{b} & $|\mathcal{Z}|$ & --- & $0.0026^{+0.0004}_{-0.0003}$\\
Free part of $\mathcal{Z}$ & $|\mathcal{Z}^{\rm free}|$ & --- & $0.0027^{+0.0007}_{-0.0004}$\\
Forced part of $\mathcal{Z}$ & $|\mathcal{Z}^{\rm forced}|$ & --- & $0.0046^{+0.0013}_{-0.0011}$\\
Orthogonal combination & $|W|$ & --- & $0.0084^{+0.0231}_{-0.0057}$\\
Free part of $W$ & $|W^{\rm free}|$ & --- & $0.0084^{+0.0230}_{-0.0056}$\\
Forced part of $W$ & $|W^{\rm forced}|$ & --- & $0.0012^{+0.0005}_{-0.0004}$\\
\enddata
\tablenotetext{a}{We performed an additional fit using a non-informative uniform prior on the planet masses, $M_{b,c}\sim\mathcal{U}(1.0\,M_\oplus,\ 20.0\,M_\oplus)$, to assess the sensitivity of our results. The lower bound of $1\,M_\oplus$ excludes the low-mass branch of the mass--eccentricity degeneracy of near-resonant TTVs \citep{lithwick2012extracting,hadden2017kepler}, which is physically unreasonable for these planets. The TTVs alone constrain the masses mainly from above, so the lower side of the posteriors is set by the priors and by the physical considerations in Figure~\ref{fig:mass_distribution}.
The resulting posterior distributions were consistent with the Gaussian-prior results within $1\sigma$ and exhibited a nearly complete overlap in the dynamical phase space (see Figure \ref{fig:res_arg} (a) and \ref{fig:mass_distribution}). 
We report the parameters derived from the log-Gaussian prior due to the improved precision.}
\tablenotetext{b}{Moduli of the combined eccentricities $\mathcal{Z}$ (Equation~(\ref{eq:complex_Z})) and $W$ (Equation~(\ref{eq:W})) and of their free and forced parts.}
\tablecomments{Observation epochs are given in BTJD $=$ BJD$_{\rm TDB}-2457000$. 
The periods and other orbital elements are osculating values at the reference epoch of $t_{\rm ref}=2450.358114$ BTJD.}
\end{deluxetable*}

\section{Discussion}
\subsection{Dynamical state}\label{sec:dynamics}
To assess the physical viability and long-term stability of the TOI-4647 system, we randomly selected 100 posterior samples from the MCMC chains and performed N-body integrations over a 10 Myr timescale using the \texttt{REBOUND} package \citep{rein2012rebound}. 
The instability criteria employed here was defined by a mutual separation distance of $d < 3 \, r_{H}$ between the two planets, where $r_H$ is the mutual Hill radius. 
Additional instability criteria included an orbital eccentricity exceeding 0.99 or a semi-major axis beyond 10.0 AU. 

As expected, all 100 tested configurations remained stable throughout the entire 10 Myr integration, further confirming the robustness of our derived orbital solution despite the remarkably compact architecture of the system.
Low-mass planets systems can maintain long-term stability even with minimum period ratios as small as $\sim 1.25$ on Gyr timescales \citep{terquem2007migration, chambers1996stability}.
With a period ratio of 1.253, TOI-4647 lies close to this limit.

\begin{figure*}[ht!]
    \epsscale{0.7}
    \plotone{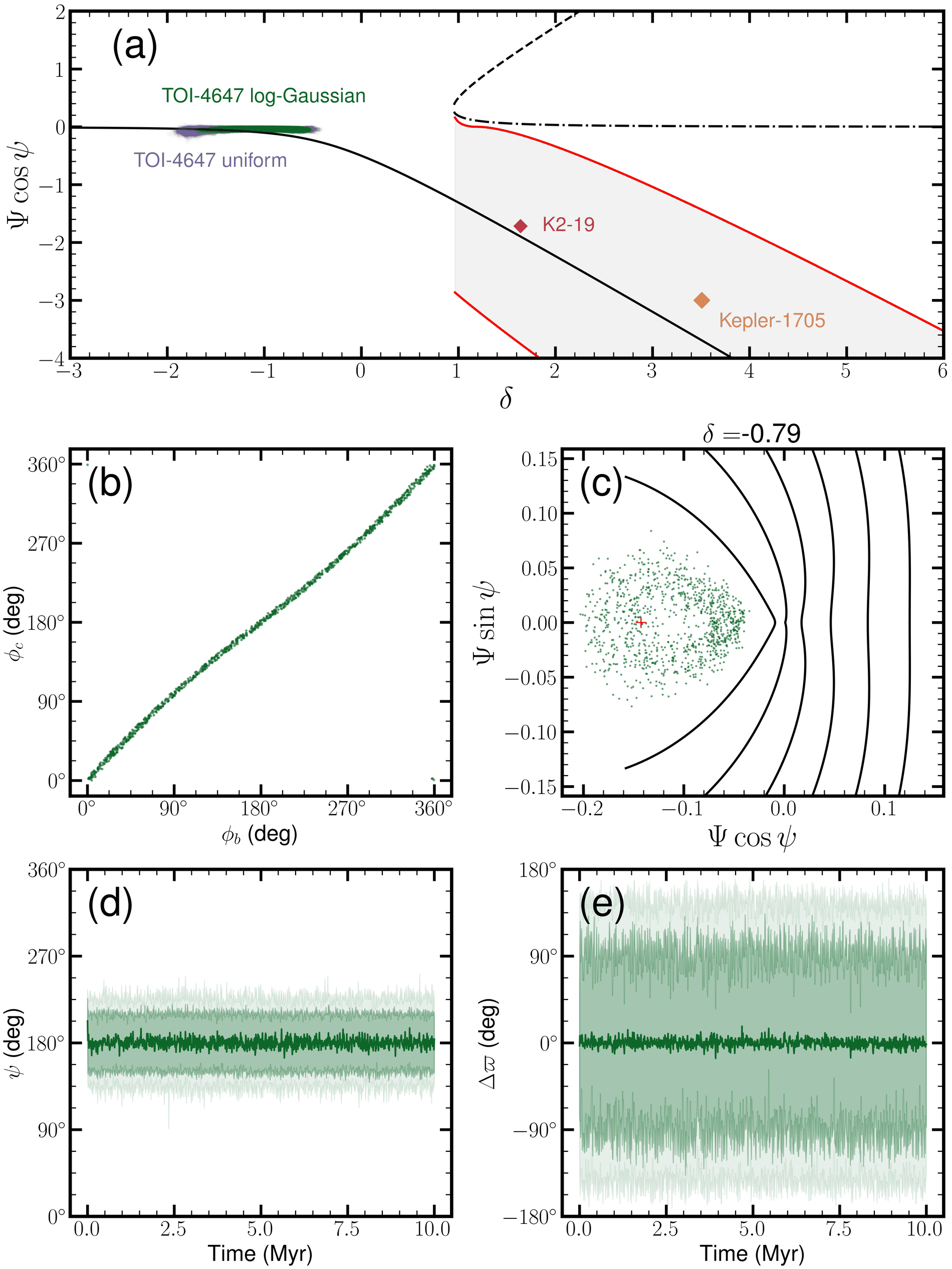}
    \caption{The dynamical state of posterior solution with different mass priors.
    (a) The posterior solutions of TOI-4647 for the logarithmic Gaussian (green) and uniform (purple) mass priors, which overlap, together with Kepler-1705 and the 3:2 pair K2-19 b--c, which is mapped with the coefficients of its own resonance; each is labelled in the panel.
    The resonance regime is shown in grey.
    The stable equilibrium points 1 and 2 are denoted by the black solid and dot-dashed lines, respectively, while the unstable equilibrium point 3 is indicated by the black dashed line. 
    The red solid curve represents the separatrix of the resonance.
    (b) The evolution of $\phi_b$ and $\phi_c$ in a typical posterior solution evolution during 10Myr.
    (c) The integrated orbit of typical posterior solution of TOI-4647 on the action-angle phase space at $\delta$ = -0.79 during 10Myr.
        The black solid lines represent the contours of the Hamiltonian (Equation \ref{eq:Hamiltonian}), corresponding to the dynamical trajectories in the phase space.    
        The red plus signs denote the stable equilibrium points of the Hamiltonian.
    (d) The resonance arguments $\psi=5\lambda_c-4\lambda_b-\hat{\varpi}$ evolution of 100 random samples from TTV MCMC fitting posterior distribution during 10Myr.
        The shaded regions indicate the 68\% and 95\% credible intervals of the posterior samples.
    (e) The arguments $\Delta \varpi = \varpi_c - \varpi_b$ evolution, as in (d).
    }
    \label{fig:res_arg}
\end{figure*}

Furthermore, we tracked the evolution of the orbital elements and resonant arguments throughout the 10 Myr integration. 
A detailed inspection of the dynamical evolution reveals a sophisticated resonant structure. 
To quantify the proportion of posterior samples exhibiting circulation in their classical first-order MMR arguments
\begin{equation}
\phi_{b/c}=5\lambda_c-4\lambda_b-\varpi_{b/c},
\label{eq:phi}
\end{equation}
we adopted a numerical classification criterion: a posterior realization is categorized as circulating if the peak-to-peak variation of $\phi_{b/c}$ exceeds 95\% of the full $2\pi$ range, i.e., $\max(\phi_{b/c})-\min(\phi_{b/c})>0.95\times2\pi$.
Based on this criterion, we found that $100\%$ of $\phi_{b}$ and $85\%$ of $\phi_{c}$ samples classified as circulating over the 10 Myr baseline (Figure \ref{fig:res_arg} (b)). 
In striking contrast, we identified a robust libration feature (94\%) in the composite resonant angle
\begin{equation}
\psi=5\lambda_c-4\lambda_b-\hat{\varpi},
\label{eq:psi}
\end{equation}
which is derived from the second fundamental model.
Here, the weighted periastron phase $\hat{\varpi}$ \citep{sessin1984motion,dai2023toi} is defined as:
\begin{equation}
\hat{\varpi} = \arctan [\frac{f e_b\sin\varpi_b+g e_c\sin\varpi_c}{f e_b\cos\varpi_b+g e_c\cos\varpi_c}],
\label{eq:varpi}
\end{equation}
where $e$ and $\varpi$ are eccentricity and argument of periapsis plus longitude of ascending node of planets, the subscript $b/c$ represents each planet.
$f$ and $g$ are the resonance coefficients of Equation~(\ref{eq:complex_Z}).

To integrate the phase information $\psi$ and further elucidate the resonant architecture of the system, we projected the MCMC posterior samples and their corresponding dynamical evolution onto the phase space. 
Following the Hamiltonian framework \citep{nesvorny2016dynamics, wang2026adolescent}, we used a set of canonically transformed variables defined as:

\begin{equation}
\mathcal{H}=-(\Psi-\delta)^{2}-\sqrt{2 \Psi} \cos \psi,
\label{eq:Hamiltonian}
\end{equation}
where $\Psi$ is its corresponding conjugate action, $\delta$ could be a quantified distance away from the exact resonance in a range.
In this normalization \citep{nesvorny2016dynamics}, a resonance separatrix, the invariant structure that separates the resonance domain from the rest of the phase space, exists only for
\begin{equation}
\delta>\delta_{\rm crit}\approx0.945.
\label{eq:delta_crit}
\end{equation}
Below it, and in particular for all $\delta<0$, the Hamiltonian has a single stable equilibrium at $\psi=\pi$ and no separatrix, so that $\psi$ can librate about this off-origin center without the pair being trapped in resonance.

As illustrated in Figure \ref{fig:res_arg} (a), the posterior distributions derived for TOI-4647 under different mass priors exhibit significant overlap, indicating that the dynamical solution is not heavily biased by the prior choice. 
All posterior solutions lie below the bifurcation value $\delta_{\rm crit}\approx0.945$ above which a resonance separatrix exists, so the system does not lie in the 5:4 MMR. This is consistent with the full $0-2\pi$ circulation observed for the classical resonant arguments $\phi_b$ and $\phi_c$.

The evolution of the classical first-order MMR arguments, $\phi_b$ and $\phi_c$, is presented in Figure \ref{fig:res_arg} (b), both of which exhibit full $0-2\pi$ circulation rather than libration in a limited range.
In contrast, the composite resonant angle $\psi$ shows a clear libration around $\pi$ with a remarkably small amplitude. 
The phase-space evolution for a representative solution is shown in Figure \ref{fig:res_arg} (c), the confined variations of the angle confirm that $\psi$ librates. Because this solution lies at $\delta=-0.79$, where no separatrix exists, the libration does not indicate that the pair is trapped in resonance.
This dynamical behavior arises because the state of the system lies sufficiently close to the stable equilibrium point—represented by the solid black line in Figure \ref{fig:res_arg} (a)—forcing the angle $\psi$ to oscillate within a narrow range of about $\pi$ \citep{nesvorny2016dynamics}. 

A relatively small detuning is also necessary for a prominent libration of $\psi$.
In Figure~\ref{fig:res_arg} (c), the trajectory encircles the stable equilibrium (red plus, at $\Psi_{\rm eq}\approx0.14$) without enclosing the origin, which is why $\psi$ remains close to $\pi$.
The distance of this equilibrium from the origin measures the forced part of the combined eccentricity, which decreases as the detuning increases, analogous to the forced eccentricity $\propto1/\Delta$ of near-resonant pairs \citep{lithwick2012extracting}, whereas the size of the loop is set by the free eccentricity. 
For a larger detuning, the equilibrium would lie closer to the origin, and a loop of the same size would enclose the origin, so that $\psi$ would circulate. 
The moderate detuning of TOI-4647 keeps the equilibrium far enough from the origin for $\psi$ to librate despite the non-zero free eccentricity.
Such libration of $\psi$ outside the formal resonance is common among near-resonant Kepler pairs, for which $\psi$ clusters around $\pi$ up to $\Delta\approx0.6\%$ wide of exact commensurability \citep{goldberg2023dynamics}; with $\Delta\approx0.25\%$, TOI-4647 lies in this regime.

Furthermore, Figure \ref{fig:res_arg} (d) illustrates the evolution of $\psi$ for 100 random samples drawn from the TTV MCMC posterior distribution over a 10 Myr timescale. 
The fact that the vast majority of these samples exhibit persistent libration around $\pi$ underscores the statistical robustness of the libration of $\psi$.

To ensure a conservative analysis, we excluded the subset of solutions that exhibit significant forced eccentricities, that is individual resonant angles ($\phi_b$, $\phi_c$) show a trend of oscillation around $0$, $\pi$, respectively.
Even among the remaining samples where $\phi_b$ (100\%) and $\phi_c$ (86\%) undergo full $0-2\pi$ circulation, the composite resonant angle $\psi$ (93\%) remains predominantly in a state of libration. 
This prevalent behavior across the posterior distribution provides robust evidence that TOI-4647 is in a near-resonant state just wide of the 5:4 MMR, in which $\psi$ librates while $\phi_b$ and $\phi_c$ circulate. 
Furthermore, the dominance of this librating mode is consistent across two tested mass priors, reinforcing the conclusion that the TOI-4647 system lies close to the 5:4 MMR.

We also have tracked the evolution of the resonant angles with a high time resolution to obtain the circulation or libration periods.
After performing a Lomb-Scargle periodogram analysis on the evolution of the resonant angles, we identified a dominant periodicity of $P_{\phi} = 2.50$ yr and $P_{\psi} = 2.27$ yr (Figure~\ref{fig:periods_histogram}).
The identified period of $P_{\phi}$ for the circulation of $\phi_{b/c}$ is in excellent agreement with the observed long-period TTV modulation ($P_{TTV} = 2.58$ yr and $P_{super} = 2.45$ yr), confirming that the macroscopic timing anomalies are driven by synodic circulation relative to the 5:4 MMR.

Although $\phi_b$ and $\phi_c$ circulate, their dominant period ($\sim2.5$ yr) is close to the libration period of $\psi$ ($\sim2.27$ yr). 
Both are close to the super-period, not to the much longer secular timescales ($\sim10^2$ yr): $\phi_b$ and $\phi_c$ circulate as $\theta=5\lambda_c-4\lambda_b$ advances relative to the slowly moving free apsides, while $\psi$ librates slightly faster because $\dot{\theta}$ itself varies as the pair exchanges eccentricity. 
Linearizing Equation~(\ref{eq:Hamiltonian}) about the stable equilibrium gives
\begin{equation}
\frac{P_{\phi}}{P_{\psi}}\simeq\left(1+\frac{2\Psi_{\rm eq}}{\Psi_{\rm eq}-\delta}\right)^{1/2},
\label{eq:period_ratio}
\end{equation}
which yields $\approx1.14$ for the representative solution ($\delta=-0.79$, $\Psi_{\rm eq}\approx0.14$), consistent with the measured value of $2.5/2.27\approx1.10$.
Such a state, wherein a system exhibits mixed-mode libration without occupying a classical resonance kernel, represents a rare and significant find in the known exoplanet population.

\subsection{Origin of the Mixed State}\label{sec:mixed}
The mixed state is also found in Kepler-1705 \citep{leleu2021alleviating}, whose pair of super-Earths has orbital periods of 9.04 and 11.28 days, close to those of TOI-4647, and in K2-19 (b and c) \citep{petit2020resonance}; the positions of both pairs are included in Figure~\ref{fig:res_arg} (a) for comparison.
In both systems the circulation of the classical angles is accompanied by libration of $\Delta\varpi$ around zero, i.e.\ by apsidal alignment, a configuration that, like apsidal anti-alignment, is common in resonant and secularly interacting planet pairs \citep{chiang2001apsidal,lee2002dynamics,beauge2003extrasolar,ji2003apsidal,ji2003librating}.
This suggests that the mixed state is tied to apsidal alignment.

The link between the mixed state and apsidal alignment follows from the near-resonant decomposition of each eccentricity vector into a free part and a forced part that co-rotates with $\theta=5\lambda_c-4\lambda_b$ \citep{lithwick2012extracting}.
An angle measured from a vector librates when the forced part dominates and circulates when the free part dominates, so that
\begin{equation}
\begin{array}{ll}
\phi_{b/c}\ {\rm circulates} & {\rm if}\ \ e_{b/c}^{\rm free}>e_{b/c}^{\rm forced},\\
\psi\ {\rm librates} & {\rm if}\ \ |\mathcal{Z}^{\rm free}|<|\mathcal{Z}^{\rm forced}|.
\end{array}
\label{eq:free_forced}
\end{equation}
With $X\equiv|f|e_b^{\rm free}$, $Y\equiv g\,e_c^{\rm free}$, $X_0\equiv|f|e_b^{\rm forced}$ and $Y_0\equiv g\,e_c^{\rm forced}$ ($f<0<g$), the libration condition of $\psi$ becomes
\begin{equation}
\frac{X^2+Y^2-(X_0+Y_0)^2}{2XY}<\cos\Delta\varpi^{\rm free}\le1 .
\label{eq:alignment}
\end{equation}
When $\phi_b$ and $\phi_c$ circulate and the free parts dominate, the left-hand side approaches $(X^2+Y^2)/(2XY)\ge1$, so that Equation~(\ref{eq:alignment}) holds only if the free eccentricities are nearly aligned, $\Delta\varpi^{\rm free}\simeq0$, with $X\simeq Y$.
Then $\Delta\varpi$ librates around zero, and the identity $\phi_b-\phi_c=\Delta\varpi$ makes the two classical angles circulate together.
For TOI-4647, the posterior distribution of $\Delta \varpi$ is centered at zero (Figure~\ref{fig:res_arg} (e)), and Equation~(\ref{eq:alignment}) is satisfied in all posterior N-body runs that show the mixed state.

To separate the roles of the two planets, we write the eccentricity vectors $z_{b/c}$ in terms of $\mathcal{Z}$ (Equation~(\ref{eq:complex_Z})) and the orthogonal combination
\begin{equation}
W=\frac{g z_b-f z_c}{\sqrt{f^2+g^2}}.
\label{eq:W}
\end{equation}
The resonant term depends on $\mathcal{Z}$ alone, which therefore sets $\psi$, whereas the forced part of $W$ is small ($|W^{\rm forced}|\approx0.26\,|\mathcal{Z}^{\rm forced}|$ for TOI-4647) and is neglected here.
A free part $W^{\rm free}$ adds aligned free eccentricities with $|f|e_b^{\rm free}=g\,e_c^{\rm free}$ to both planets while leaving $\mathcal{Z}$ unchanged, which is the alignment derived above.
$W^{\rm free}$ makes $\phi_b$ and $\phi_c$ circulate once
\begin{equation}
\begin{array}{ll}
\phi_b: & g|W^{\rm free}|+|f||\mathcal{Z}^{\rm free}|>|f||\mathcal{Z}^{\rm forced}|,\\
\phi_c: & |f||W^{\rm free}|+g|\mathcal{Z}^{\rm free}|>g|\mathcal{Z}^{\rm forced}|,
\end{array}
\label{eq:mixed_criteria}
\end{equation}
respectively, whereas $\psi$ keeps librating while $|\mathcal{Z}^{\rm free}|<|\mathcal{Z}^{\rm forced}|$.

The TTVs, however, constrain these two combinations very differently. Because the TTV signal depends mainly on $\mathcal{Z}$ \citep{lithwick2012extracting}, $\mathcal{Z}^{\rm free}$ is well determined and $|\mathcal{Z}^{\rm free}|<|\mathcal{Z}^{\rm forced}|$ in 97\% of the posterior samples, whereas $W$ is only weakly constrained.
We tested these criteria with short N-body integrations in which free parts $W^{\rm free}$ and $\mathcal{Z}^{\rm free}$ of different amplitudes were added to the tidally damped configuration at the observed offset; the resulting dynamical states follow Equations~(\ref{eq:free_forced}) and (\ref{eq:mixed_criteria}) (Figure~\ref{fig:nbody_map}).

The mechanism is common to the three systems, which differ in that Kepler-1705 and K2-19 (b and c) lie inside the separatrix of the second fundamental model (shaded region in Figure~\ref{fig:res_arg} (a)), so that their mixed angles librate in resonance, whereas TOI-4647 lies at $\delta<0.945$, where no separatrix exists and $\psi$ librates without resonant trapping.
This near-resonant state is consistent with the finding that planet pairs with short-period inner planets ($P_{\rm inner}<15$ d) typically settle wide of resonance through tidal dissipation \citep{delisle2014tidal}.

\subsection{Formation}\label{sec:formation}
To place TOI-4647 in an evolutionary context, we measured the stellar rotation period $P_{\rm rot}$ with Lomb-Scargle periodograms of the PDCSAP light curves of the individual TESS sectors and of the concatenated data.
All sectors give $P_{\rm rot}\sim6.0$ days except Sector 84, which is dominated by the harmonic at $2\,P_{\rm rot}$ (Figure~\ref{fig:stellar_period}); we adopted the period of the concatenated data, confirmed by visual inspection of the phase-folded light curve, and imposed an uncertainty floor to account for stellar differential rotation.
The gyrochronology relations of \citet{mamajek2008improved} then give an age of $392.7\pm156.6$ Myr, so TOI-4647 is a young system whose tidal evolution may still be in progress.

\begin{figure*}[ht!]
    \epsscale{0.75}
    \plotone{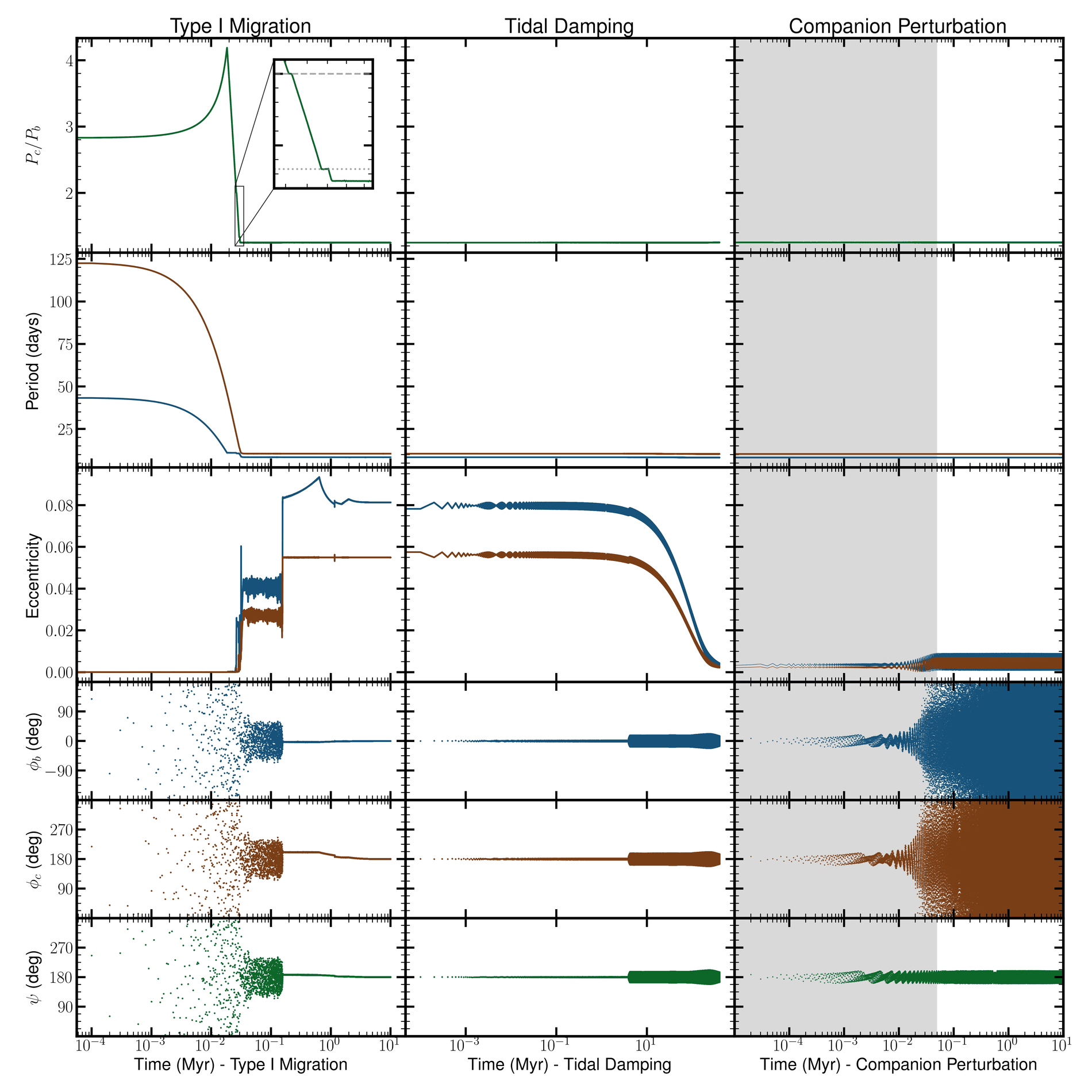}
    \caption{The evolution of planets in TOI-4647 system.
    The left column shows the evolution of the system during the orbital migration process, and the middle column shows the evolution after the dissipation of the protoplanetary disk with tidal damping, integrated for 400 Myr. 
    The right column shows the continuation from the end state of tidal damping, with the same tides still included, after an outer $10\,M_\oplus$ companion at 48 d is added; the grey band marks the first 50 kyr, during which the companion's mass is raised.
    The top panels show the period ratio $P_c/P_b$; the inset zooms in on the short intervals during which the pair is temporarily trapped near the 2:1 (dashed line) and 4:3 (dotted line) commensurabilities.
    The blue and dark orange curves represent the inner and outer planets, respectively.
    The bottom three panels show the classical resonant angles $\phi_b$ and $\phi_c$ (Equation~(\ref{eq:phi})) and the composite angle $\psi$ (Equation~(\ref{eq:psi})), with $\phi_b$ wrapped about $0^\circ$ and $\phi_c$ and $\psi$ about $180^\circ$.}
    \label{fig:migration}
\end{figure*}

To investigate whether the 5:4 MMR can form through convergent migration, we modeled two planets of $2.5$ and $4.0\,M_{\oplus}$ in a disk based on the Minimum-Mass Solar Nebula \citep{hayashi1981structure}, with an initial surface density $\Sigma_0=1700$ g$\cdot$cm$^{-2}$ and a gas depletion timescale of 1.0 Myr, including only Type I migration, which dominates for planets below $30\,M_{\oplus}$ \citep{papaloizou2000orbital}.
Planet b reaches the disk's inner edge at 0.1 AU \citep{koenigl1991disk, pan2020near} within approximately 20 kyr and stalls there until the convergent migration of planet c leads to a resonant encounter (Figure~\ref{fig:migration}).
On the way, the pair is temporarily trapped near the 2:1 and 4:3 commensurabilities for only $\approx0.4$ and $\approx0.8$ kyr and crosses the 3:2 commensurability without being trapped (inset of Figure~\ref{fig:migration}), so that the wider resonances leave footprints only for a short time.
The pair is captured into the 5:4 MMR at $\approx 30$ kyr and migrates inward as a resonant pair until planet c also stalls near the inner edge.
Capture into the 5:4 MMR is rare: only one of 200 simulations with varied initial conditions (0.5\%) ended in it, consistent with the observed frequency of $\sim1.0\%$ in the known exoplanet population.

After the disk dissipates, we followed the tidal evolution for 400 Myr, comparable to the age of the system (middle column of Figure~\ref{fig:migration}).
Tidal dissipation in the planets slowly drives the pair wide of the commensurability: the mean period ratio grows from 1.2501 to 1.2530, i.e.\ $\Delta\approx0.24\%$, close to the observed $0.25\%$, with periods $P_b\approx8.2$ days and $P_c\approx10.3$ days, while the eccentricities are damped to the order of $10^{-3}$.
Tidal damping, however, also removes the free eccentricity, so that $\phi_b$, $\phi_c$ and $\psi$ all librate with $\Delta\varpi\approx\pi$ until the end of the run, unlike the observed state.

Because migration and tidal damping remove the free eccentricity (Figure~\ref{fig:migration}; see also \citealt{goldberg2023dynamics}), the observed state requires a source of $W^{\rm free}$.
This agrees with \citet{laune2022apsidal}, who showed that convergent migration with eccentricity damping by the disk always leads to apsidal anti-alignment, as in Figure~\ref{fig:migration}, whereas eccentricity driving can produce aligned apsides, and with K2-19, whose eccentricities are difficult to reconcile with smooth disk migration \citep{petit2020resonance}.
Possible sources are stochastic forcing by disk turbulence \citep{rein2009evolution, goldberg2023dynamics}, eccentricity driving by the disk \citep{laune2022apsidal} and planetesimal scattering \citep{chatterjee2015planetesimal}, although the free eccentricity excited in these ways is gradually damped by tides, and the secular forcing by an undetected outer planet, which tidal damping cannot remove.

An outer companion acts on the pair through secular forcing, on timescales much longer than the super-period, so that its contribution appears in the free parts of $z_b$ and $z_c$ and is maintained against tidal damping as long as the companion is present \citep{mardling2007long}.
We also considered the above scenarios in our simulations with the same tides still included, after adding a representative outer companion of $10\,M_\oplus$ on an orbit with $P=48$ days with $e=0.05$ and a mutual inclination of $3^\circ$ to the pair, whose mass was raised smoothly over the first 50 kyr (right column of Figure~\ref{fig:migration}).
As the companion's mass grows, the free eccentricities of the two planets become aligned: within $\approx50$ kyr, $\Delta\varpi$ changes from libration around $\pi$ to libration around zero, and $\phi_b$ and $\phi_c$ begin to circulate, while $\psi$ keeps librating around $\pi$.
This mixed state then persists against tidal damping for the rest of the run, reproducing the observed dynamical state; the ratio $e_b/e_c\approx1.18$ is close to $g/|f|=1.12$, as expected when $W^{\rm free}$ dominates the free eccentricities.

Such a companion would not be detectable in the present TTVs and would induce a radial-velocity semi-amplitude of only $K \approx1.7$\,m\,s$^{-1}$; for an orientation with $i\approx86^\circ$ its impact parameter $b\approx4.5$, so it would not transit, consistent with the detection of only two transiting planets.
The astrometric signature of the proposed companion ($\approx0.06\,\mu$as at 117 pc) is also far below the Gaia DR4 \citep{gaia2016gaia,gaia2026dr4} sensitivity.
Companions spanning a wide range of masses, periods, eccentricities and inclinations can supply a comparable $W^{\rm free}$, and the present data cannot constrain these parameters effectively. 
Radial-velocity and longer-baseline transit observations can test for such a companion, and we leave a systematic exploration of the companion parameter space to future work, once such data are available.

\subsection{Relation of the Mass and Radius}\label{sec:mass_radius}
\begin{figure}[ht!]
\centering
    \plotone{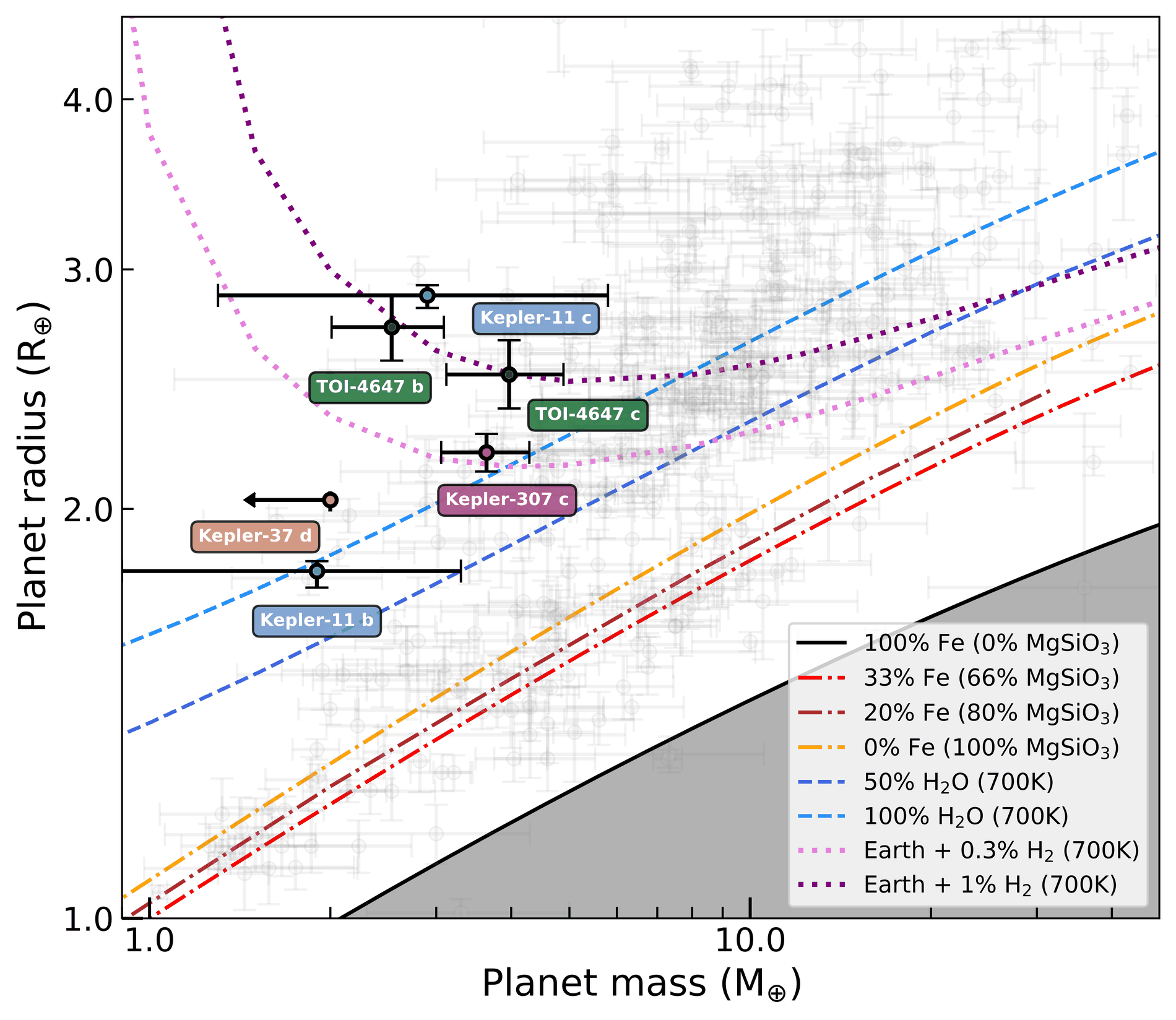}
    \caption{Mass-radius diagram for planets selected from the NASA Exoplanet Archive with mass and radius precisions better than 50\%. 
    TOI-4647 b and c are represented by green circles. 
    For comparison, other systems with planets in or near 5:4 MMRs are plotted: Kepler-11 b and c (light blue circles), Kepler-307 c (purple circle), and Kepler-37 d (light orange circle). 
    Note that for Kepler-37 d, only a upper mass limit is available.
    The graph was created using the open-source code \texttt{mr-plotter}.
    \label{fig:m_r}}
\end{figure}

As summarized in Table \ref{tab:transit} and \ref{tab:ttv}, TOI-4647 b and c are characterized as super-Earths with relatively low masses. 
By adopting the stellar radius from the NASA Exoplanet Archive ($R_{\star} = 0.968^{+0.047}_{-0.047} \,R_{\odot}$) and our derived 
$R_p/R_{\star}$ ratios, we calculated the planetary radii of $2.72\pm{0.15} \,R_{\oplus}$ and $2.51^{+0.15}_{-0.14} \,R_{\oplus}$ for planets b and c, respectively. 
Figure \ref{fig:m_r} illustrates the positions of TOI-4647 b and c in the mass-radius diagram, compared with a sample of confirmed planets with mass and radius precisions better than 50\% \citep{zeng2019growth}.
The plot was generated using the \texttt{mr-plotter} package \citep{2023A&A...675A..52C}.

Based on our current mass and radius derivations, both TOI-4647 b and c exhibit remarkably low bulk densities. 
This could be due to the TTV-derived masses are usually lower than RV-derived masses \citep{weiss2014mass,dai2015doppler,hadden2017kepler,agol2017transit}.
While such low density planets are relatively rare within the broader exoplanet population, several confirmed planets lying in or near a 5:4 MMR occupy a similar region of the parameter space. 
For comparison, we have included benchmark low density planets near the 5:4 MMR in Figure \ref{fig:m_r}. 
Similarly, all six planets in the Kepler-11 system possess low bulk densities, with planets b and c also located near the 5:4 MMR \citep{lissauer2013all}.

The low densities inferred for TOI-4647 b and c strongly suggest the presence of a hydrogen-dominated atmospheric envelope. 
As shown in Figure \ref{fig:m_r}, both planets align closely with the Earth-like core + 1\% $H_2$ envelope composition line.
We estimated the atmospheric envelope mass fractions by interpolating the thermal evolution models \citep{hadden2017kepler, lopez2014understanding}, which relate the planetary mass, radius, incident flux, and H/He envelope fraction.
Because the estimated system age ($392.7\pm156.6$ Myr) lies between the tabulated evolutionary stages \citep{lopez2014understanding}, we derived the H/He mass fractions of $1.62^{+0.25}_{-0.28}\%$ for planet b and $1.23^{+0.29}_{-0.24}\%$ for planet c, respectively, by interpolating the age of TOI-4647 using evolutionary models.
These values are consistent with Figure \ref{fig:m_r} and the scenario in which sub-Neptune-sized planets can maintain radii of $\sim3\,R_\oplus$ despite possessing only a modest fraction of their mass in hydrogen and helium \citep{wu2013density}.
That is, planetary radii are generally larger at young ages as the planets retain significant primordial heat and have not yet undergone cooling down.

However, TOI-4647 b and c, owing to their short orbital periods, are likely to be subject to substantial photoevaporation driven by high-energy stellar irradiation \citep{jin2014planetary,fulton2017california,owen2017evaporation,jin2018compositional,zhang2023detection}. 
This process can gradually erode the outer layers of a planet's volatile envelope over secular timescales. 
We further compare the  cumulative stellar XUV energy $E_{\rm XUV}$ received by each planet over the system lifetime and the current gravitational binding energy of the planets $E_{\rm bind}$.

$E_{\rm XUV}$ is calculated by:
\begin{equation}
    E_{XUV} = \pi R_p^2 \int F_{XUV}(t) dt,
    \label{E_xuv}
\end{equation}
where $F_{XUV}$ is the empirical scaling law for an age greater than 100 Myr \citep{ribas2005evolution}:
\begin{equation}
    F_{XUV}(t) = 29.7(age/Gyr)^{-1.23}(a/AU)^{-2}erg\,s^{-1}\,cm^{-2},
    \label{eq:flux_xuv}
\end{equation}
where $R_p$ is planetary radius and $a$ is semi-major axis of planet. In an earlier age period, we assumed a saturated XUV emission level \citep{lopez2012thermal, lopez2014understanding}. 

Using the median planetary parameters, we obtained $E_{\rm XUV}/E_{\rm bind}=0.48$ for TOI-4647 b and $E_{\rm XUV}/E_{\rm bind}=0.11$ for TOI-4647 c.
Since both ratios are substantially below unity, complete removal of the inferred H/He envelopes appears unlikely under the assumption that the planets remained at their current orbital distances throughout their evolution \citep{lopez2014understanding}.

The above estimate of $E_{\rm XUV}$ represents an upper limit because it assumes that the planets have remained at their current orbital distances throughout their entire evolution histories. 
If the planets formed beyond the snow line and migrated inward, as suggested by their substantial volatile envelopes, the actual cumulative XUV irradiation would have been lower.
On the other hand, for highly irradiated TOI-4647 b and c, the mass-loss efficiency is significantly reduced because a substantial portion of the absorbed XUV energy is diverted into recombination and radiation \citep{lissauer2013all}.

Therefore, the survival of low-density atmospheres at such close orbital separations raises important questions regarding their formation and evolutionary histories. 
One possibility is that the planets formed beyond the snow line, where the accretion of primordial H/He envelopes is more efficient, and subsequently migrated inward to their current configuration \citep{lee2016breeding}.
A massive protoplanetary disk favors this picture in two ways. 
First, a higher surface density allows the cores to grow faster and to larger masses, and provides a larger gas reservoir from which they can accrete primordial H/He envelopes before the disk disperses \citep{ida2004toward}. 
Second, the Type I migration timescale is inversely proportional to the gas surface density, $\tau_a\propto\Sigma^{-1}$ \citep{tanaka2002three, cresswell2006evolution, cresswell2008three, ida2008toward}, so that planets formed farther out migrate inward rapidly and can pass through wider first-order resonances (e.g., the 2:1, 3:2 and 4:3 MMRs in Figure~\ref{fig:migration}), whose capture requires sufficiently slow migration \citep{ogihara2013condition}, before settling into the compact 5:4 configuration. 
The MMSN-like disk adopted in our migration model ($\Sigma_0=1700$\,g\,cm$^{-2}$; Section~\ref{sec:formation}) lies in this regime.
Since atmospheric evolution and composition are not the focus of this paper, only a simple estimation is provided here. 
More detailed studies require more accurate mass, radius, and spectral data, as well as more precise evolutionary models. 

\section{Summary}

In this study, we performed a comprehensive photometric and dynamical analysis of the TOI-4647 system using multi-year TESS observations. We identify two inflated super-Earths near the 5:4 MMR and investigate their orbital architecture, and possible formation history.
The primary results are summarized as follows:
\begin{enumerate}[label=\textbf{\arabic*.}]
 \item \textbf{} By photometric fitting, we derived the planetary radius and mass of TOI-4647 b ($R_b = 2.72\pm{0.15} \,R_{\oplus}$, $M_b = 2.53^{+0.56}_{-0.52}\,M_{\oplus}$) and TOI-4647 c ($2.51^{+0.15}_{-0.14} \,R_{\oplus}$, $M_c = 3.97^{+0.92}_{-0.85}\,M_{\oplus}$).
 Both of them are puffy super-Earths on a near-circular orbit. 

 \item \textbf{} Although the posterior solutions lie at $\delta<0$, well below $\delta_{\rm crit}\approx0.945$ (Equation~(\ref{eq:delta_crit})), so that the planets are not in the 5:4 MMR, $\psi$ oscillates around $\pi$ because of the dynamical state close to equilibrium point.
 Since no separatrix exists in this regime, this is libration without resonant trapping: TOI-4647 is in a near-resonant state, possibly evolving away from exact 5:4 commensurability.

 \item \textbf{} Using a planetary migration model, we successfully reproduce a near 5:4 MMR configuration with the planetary mass consistent with those inferred from the TTV analysis. 
The simulation results further show that the occurrence of 5:4 MMR is low, consistent with their rarity among observed planetary systems. 
This result suggests that the formation and survival of such compact configurations require specific migration and dynamical conditions with a potential outer companion.

 \item \textbf{} 
 The estimated age of TOI-4647, $392.7\pm156.6$ Myr, indicates a young system. 
 The relatively primitive atmospheric envelopes suggest that the planets formed beyond the snow line and subsequently migrated inward. 
 Their atmospheres may still be losing mass through photoevaporation, although complete removal of the envelopes is unlikely ($E_{\rm XUV}/E_{\rm bind}<1$).
 Both the envelopes and the compact orbital configuration might point to a massive, MMSN-like disk, which supplied the gas for the envelopes and drove the fast migration ($\tau_a\propto\Sigma^{-1}$) that carried the planets through the wider resonances into the 5:4 configuration.
\end{enumerate}

TOI-4647 hosts a compact pair near the 5:4 MMR, which is rare in confirmed exoplanet systems. It provides us with an important opportunity to investigate the formation and dynamical evolution history of closely packed planetary systems. However, the limited data leave the planetary mass subject to strong parameter degeneracies \citep{hadden2017kepler, leleu2023removing}.
The low densities may therefore partly reflect biased TTV-derived masses, either through this degeneracy or through an undetected non-transiting planet, such as the outer companion discussed in Section~\ref{sec:formation}, whose contribution to the TTVs is not included in our two-planet model.
Including such a perturber would substantially increase the number of free parameters and lead to over-fitting with the limited data.
Another reason is that large transit radii may be caused by the presence of aerosols lying far above $R_p$ \citep{fossati2017aeronomical}.
As the first planet pair near the 5:4 MMR found by TESS, further observations are therefore essential to determine the orbital architecture of the system and the physical properties of the planets.
The low masses of the planets imply radial-velocity semi-amplitudes of only $\approx0.7$ and $\approx1.1$\,m\,s$^{-1}$ for planets b and c, which pose challenges for radial velocity follow-up observations of this $m_V\sim10$ star. Compared with radial velocity follow-up, additional transit observations provide a more feasible approach of extending the TTV baseline and further constraining the orbital parameters of the planets.

\section{Acknowledgments}

We thank the anonymous referee for the careful reading of our manuscript and for the constructive comments, which have significantly improved the quality of this paper.

This paper includes data collected by the \textit{TESS} mission, which are publicly available from the Mikulski Archive for Space Telescopes (MAST). 
We acknowledge the use of public TESS data from pipelines at the \textit{TESS} Science Processing Operations Center at NASA Ames Research Center and from the \textit{TESS} Science Office at MIT.
The TESS data used in this paper can be found in MAST: \dataset[doi:10.17909/t9-nmc8-f686]{\doi{10.17909/t9-nmc8-f686}}.

This research has made use of the NASA Exoplanet Archive, which is operated by the California Institute of Technology, under contract with the National Aeronautics and Space Administration under the Exoplanet Exploration Program.

\software{
\texttt{numpy} \citep{harris2020array},
\texttt{matplotlib} \citep{Hunter:2007},
\texttt{Astropy} \citep{astropy:2013, astropy:2018, astropy:2022},
\texttt{Lightkurve} \citep{2018ascl.soft12013L},
\texttt{transitleastsquares} \citep{2019A&A...623A..39H},
\texttt{wotan} \citep{2019AJ....158..143H}, 
\texttt{batman} \citep{kreidberg2015batman}, 
\texttt{emcee} \citep{foreman2013emcee},
\texttt{corner} \citep{corner},
\texttt{REBOUND} \citep{rein2012rebound}, 
\texttt{TTVFast} \citep{deck2014ttvfast},
\texttt{celmech} \citep{hadden2022celmech},
\texttt{scipy} \citep{2020SciPy-NMeth},
\texttt{dynesty} \citep{speagle2020dynesty,koposov2023joshspeagle},
\texttt{TRICERATOPS} \citep{2021AJ....161...24G,2020ascl.soft02004G},
\texttt{mr-plotter} \citep{2023A&A...675A..52C},
\texttt{celerite2} \citep{celerite1,celerite2},
\texttt{sklearn} \citep{scikit-learn},
\texttt{PyMsOfa} \citep{2023RAA....23l5015J, 2022RAA....22g2003J}
}

This work is supported by 
the National Natural Science Foundation of China (grant Nos. 12473076 and 12533011), 
the China Manned Space Project Nos. CMS-CSST-2025-A16 and CMS-CSST-2025-A18, 
the Foreign Expert Project (grant No. S20240145), 
the Strategic Priority Research Program on Space Science of the Chinese Academy of Sciences (Grant No. XDA 15020800), 
the Foundation of Minor Planets of Purple Mountain Observatory.

\appendix
\section{Supporting Information}
\setcounter{figure}{0}
\renewcommand{\thefigure}{S\arabic{figure}}
\setcounter{table}{0}
\renewcommand{\thetable}{S\arabic{table}}

\subsection{Data Reduction}
\subsubsection{Data Acquisition and Photometry}
The target star TOI-4647 (TIC 303204165) was monitored by TESS \citep{ricker2015transiting} during Sectors 42, 43, 57, 70, and 84. 
These observations provide a photometric baseline spanning from 2021 to 2024.
According to the NASA Exoplanet 
Archive\footnote[1]{\url{https://exoplanetarchive.ipac.caltech.edu/}}, 
the system hosts two planetary candidates at 8.83 d (TOI-4647.01) and 11.07 d (TOI-4647.02). 

We retrieved the Presearch Data Conditioning Simple Aperture Photometry (PDCSAP) \citep{smith2012kepler, stumpe2012kepler, stumpe2014multiscale} light curves from the Mikulski Archive for Space Telescopes (MAST). 
The PDCSAP data, processed by the TESS Science Processing Operations Center (SPOC)\citep{jenkins2016tess} pipeline, 
have been corrected for instrumental systematics and long-term trends while preserving transit signals. 
For our analysis, we utilized the 2-minute cadence data to ensure sufficient sampling of the transit events. 
Data download was performed using the \texttt{Lightkurve} Python package \citep{2018ascl.soft12013L}.

\subsubsection{Measurements for Transit Timing}
\label{sec:transit_fit}
\begin{figure*}[ht!]
    \plotone{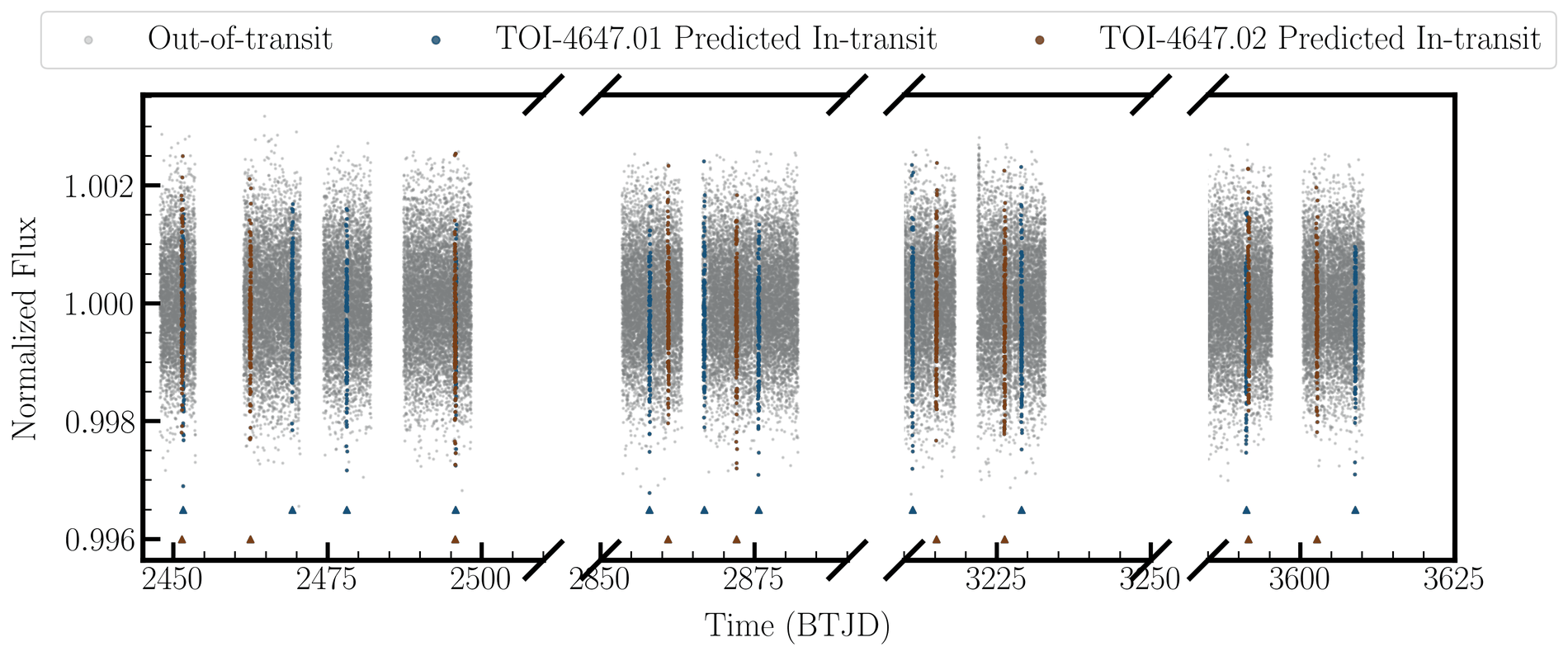}
    \caption{The detrended PDCSAP light curve of TOI-4647, with the predicted transit windows (highlighted) for TOI-4647.01 (blue) and TOI-4647.02 (dark orange).    
    }
    \label{fig:lightcurve}
\end{figure*}

To determine the initial orbital periods and transit ephemerides, we first concatenated the light curves from all available sectors and performed a global detrending. 
The PDCSAP data were detrended using the \texttt{wotan} package \citep{2019AJ....158..143H} with a biweight filter and a window length of 1.0 day (Figure~\ref{fig:lightcurve}). 
We then employed the \texttt{Transit Least Squares} (\texttt{TLS}) \citep{2019A&A...623A..39H} to search for periodic signals.
Following the identification of the period and primary transit epoch for each candidate, we measured individual transit mid-times using an iterative refinement process \citep{ford2012transit, dai2023toi}.
Individual transit mid-times were determined through an iterative refinement procedure. 

Initially, the detrended PDCSAP light curves were phase-folded using the ephemerides derived from the \texttt{TLS} analysis. 
We then performed a global Markov Chain Monte Carlo (MCMC) fit on the folded data to construct a high-fidelity transit template. 
This template was subsequently used to model each individual transit event. 
To mitigate mutual interference within the multi-planet system, the contributions of neighboring planet candidates were subtracted using the best-fit models from the preceding iteration. 
This iterative cycle—alternating between global template refinement and individual event fitting—was executed for four iterations, at which point the derived transit timings reached numerical convergence.

We adopted a transit model with a quadratic limb-darkening law using the \texttt{batman} package \citep{kreidberg2015batman} for the analysis of the phase-folded light curve. 
The orbital periods were fixed to the values derived from the \texttt{TLS} analysis, as the period is generally poorly constrained when fitting phase-folded data alone.
The free parameters for each individual planet included the planet-to-star radius ratio ($R_p/R_{\star}$), the impact parameter ($b$), and the eccentricity vector components ($\sqrt{e} \cos \omega$ and $\sqrt{e} \sin \omega$).
To account for instrumental systematics or stellar noise, a jitter term was incorporated into the fit for each candidate. 
Although these parameters were fit locally for each planet, the stellar density ($\rho_{\star}$) and the limb-darkening parameters ($u_1$ and $u_2$) were treated as global parameters shared by both candidates.
The limb-darkening coefficients $u_1$ and $u_2$ were reparameterized as $q_1$ and $q_2$ to ensure efficient and uniform sampling of the parameter space \citep{kipping2013efficient}.
Our prior selections were informed by empirical statistics and stellar properties. 
We applied a Beta prior to the eccentricity \citep{kipping2013parametrizing, cacciapuoti2022tess}, although the transit hardly constrains the eccentricity strictly.
For the photometric jitter term, a non-informative Jeffreys prior was assigned.
The stellar density was constrained by a Gaussian prior ($\mu = 1.714, \sigma = 0.408$ $gcm^{-3}$) based on the values from the NASA Exoplanet Archive; we adopted the larger of the reported asymmetric uncertainties as the standard deviation for a conservative estimate. 

\begin{figure*}[ht!]
\centering
    \plotone{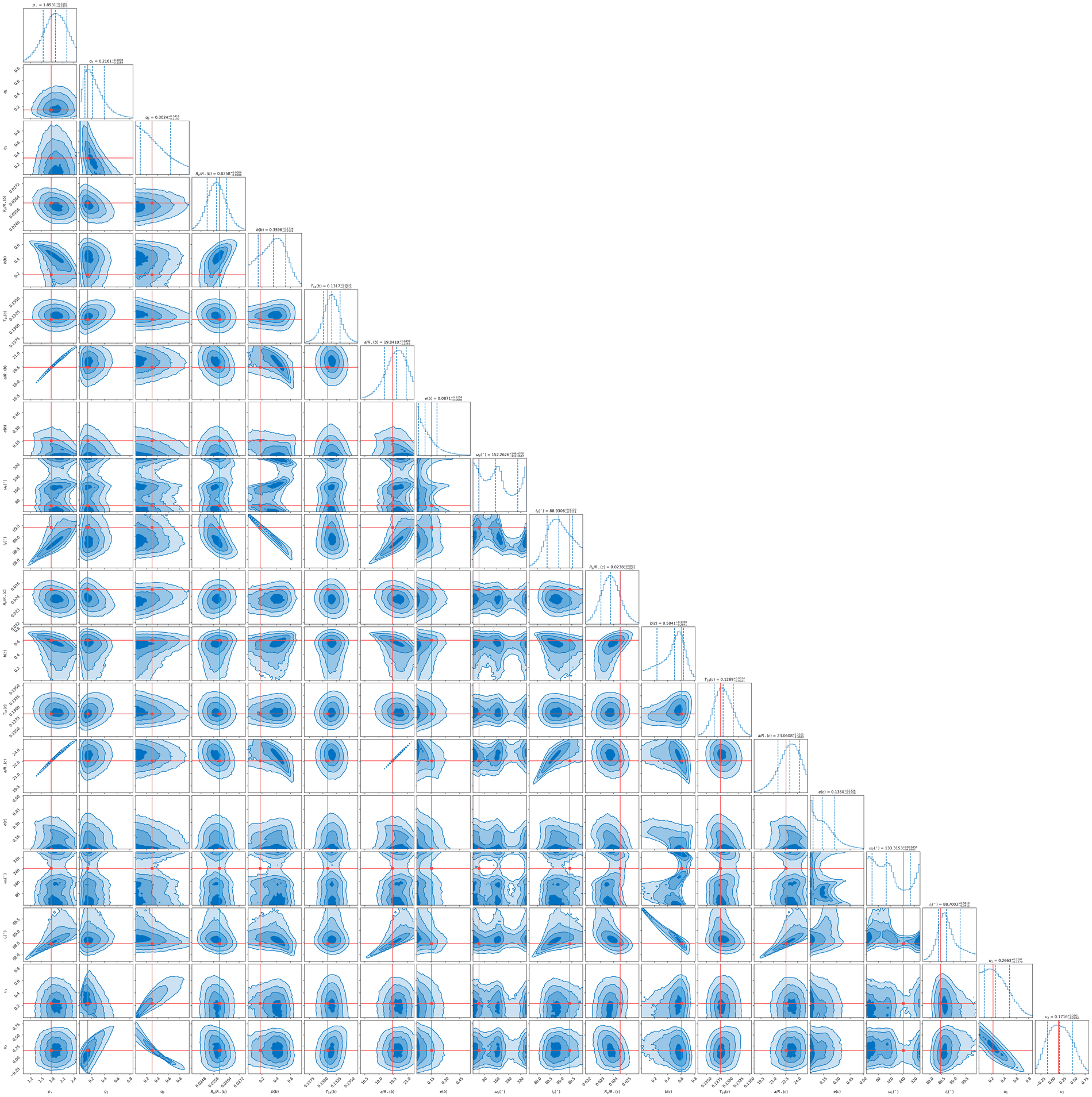}
    \caption{
        The corner figure of transit fitting of TOI-4647 phase folded lightcuvre with MCMC method.
    \label{fig:transit_corner}}
\end{figure*}

To ensure efficient convergence, we first performed a global optimization using the Differential Evolution algorithm in \texttt{SciPy} \citep{2020SciPy-NMeth} to locate the local minimum. 
This was followed by an MCMC analysis using \texttt{emcee} \citep{foreman2013emcee}, employing 128 walkers and 200,000 steps to sample the posterior distribution (Figure~\ref{fig:transit_corner}).
To avoid potential over-fitting or signal distortion introduced by the \texttt{wotan} detrending, individual transit fits were performed on the undetrended PDCSAP data. 
In the first iteration, we masked the signals of neighboring planets based on linear ephemeris predictions. 
Individual events were modeled using the \texttt{dynesty} nested sampling package \citep{speagle2020dynesty, koposov2023joshspeagle}. 
In subsequent iterations, the signals of other planets were refined and removed using the timings obtained from the last time iteration.

For these individual fits, all transit parameters (except mid-time $T_c$) were fixed to the best fit values derived from the global phase-folded fit. 
To handle the remaining stellar variability and instrumental systematics, we included a baseline offset and a Gaussian Process (GP) component with a Mat{é}rn-3/2 kernel:

\begin{equation}
k(\tau) = \sigma^2 (1+\sqrt{3}\tau/\rho) exp(-\sqrt{3}\tau / \rho)
\label{eq:GP kernal}
\end{equation}
where $\sigma$ and $\rho$ represent the amplitude and characteristic length scale, respectively.

For each event, we analyzed a data window that spanned 3.5 times the transit duration ($T_{14}$), centered on the mid-transit time predicted by the linear ephemeris.
This window size was chosen to provide sufficient out-of-transit baseline for the GP to characterize the noise properties without being influenced by adjacent transit events.
We also only save the transits that have $S/N > 3.0$ with TTV less than $4\cdot MAD$, which is calculated by the following equation 
\begin{equation}
S/N = \frac{\delta}{\sigma_F}\sqrt{N_{pts}} \simeq \frac{(R_p/R_{\star})^2}{\sigma_F}\sqrt{N_{pts}},
\label{eq:S/N}
\end{equation}
where $\delta$ is the depth of the transit, this could be similar to $(R_p/R_{\star})^2$, 
$N_{pts}$ is the number of data points within a single transit event, and $\sigma_F$ is the uncertainty of the flux. 

\subsubsection{Fitting for Transit Timing Variations}
\label{sec:ttv_fit}
TTVs were calculated as the residuals between the observed transit mid-times ($t_{obs}$) 
and the predicted times from a best-fit linear ephemeris:

\begin{equation}
(O - C) = t_{\mathrm{obs}} - (T_0 + P \cdot E),
\label{eq:TTV}
\end{equation}
where $E$ is the transit epoch, and $T_{0}$ and $P$ represent the reference epoch and the mean orbital period, respectively. 

To constrain the physical and orbital parameters of the TOI-4647 system, we performed a full N-body dynamical fit using the symplectic integrator \texttt{ttvfast} \citep{deck2014ttvfast}. 
The posterior distributions of the parameters were sampled by using the MCMC package \texttt{emcee}.

Given that the TTV-only dataset is relatively smaller, we made several simplifying assumptions.
Because the contribution of inclinations to the TTV is typically smaller than that of eccentricities, which is usually second-order for MMRs and transiting planets are near edge-on orbits,
the orbital inclinations ($i$) of both planets were fixed to the median posterior values of the transit fit (Table~\ref{tab:transit}). 
The longitudes of the ascending nodes ($\Omega$) for both planets were fixed at $0^{\circ}$, effectively assuming a near coplanar configuration. 
The stellar mass was fixed at $M_{\star} = 1.103 M_{\odot}$, consistent with the value reported in the NASA Exoplanet Archive.

\begin{figure*}[ht!]
\centering
    \plotone{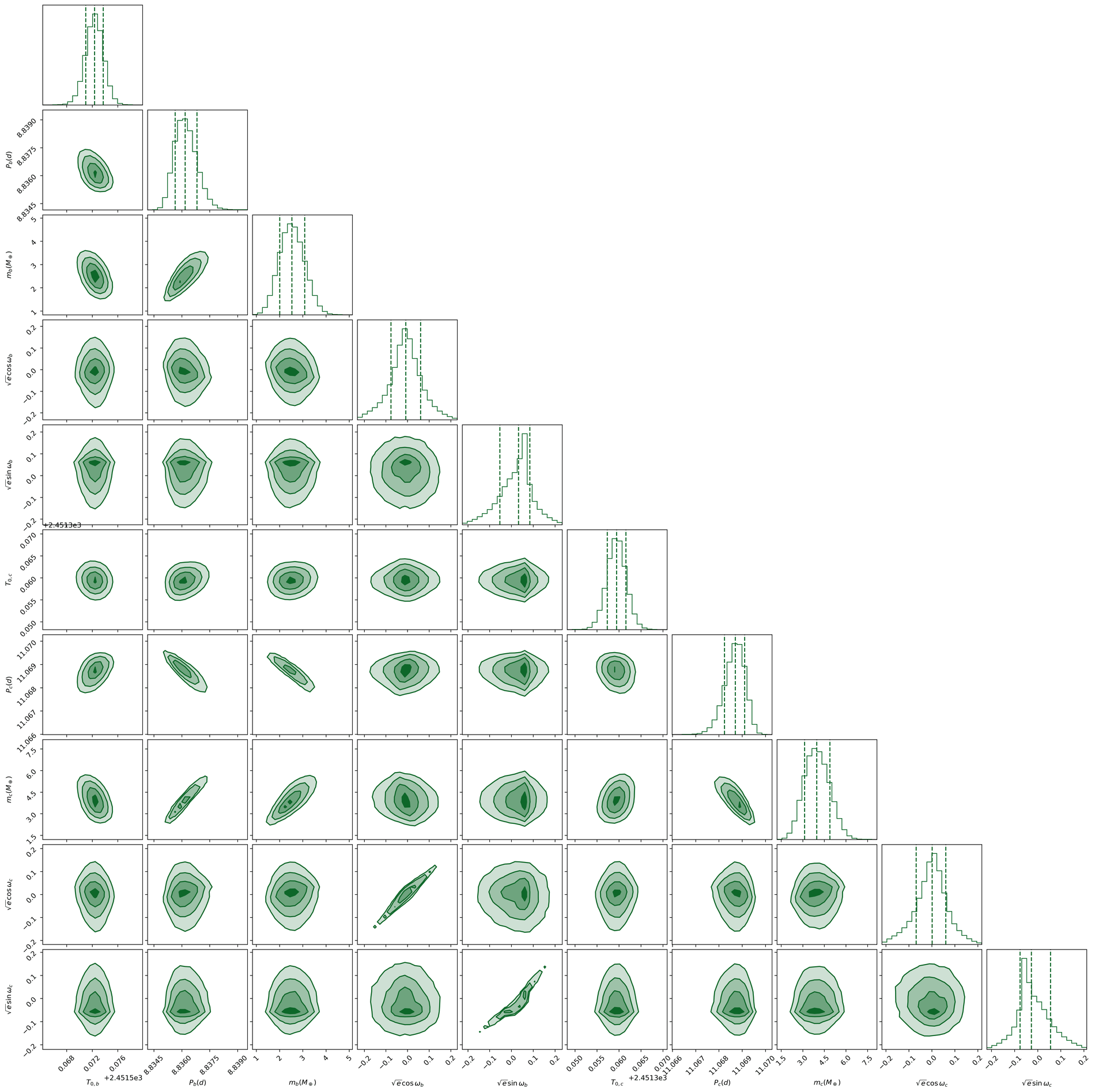}
    \caption{
        The corner figure of TTV fitting of TOI-4647 $O-C$ data with MCMC method.
    }
    \label{fig:ttv_corner}
\end{figure*}

We adopted a Gaussian prior for $ln(m_p/M_{\star})$, the $\mu$ is estimate with empirical $M\propto R^{1.49}$ \citep{muller2024mass} (where M and R are the planetary mass and radius, respectively) due to fewer data points.
For all other parameters, we applied non-informative uniform priors. 
The MCMC was initialized with 256 walkers and we ran the chains for 1,000,000 steps per walker. 
The first 500,000 steps were discarded as burn-in. 
The convergence of MCMC mentioned above was monitored using the integrated autocorrelation time, ensuring that the chains were well-mixed and longer than 50 times the maximum autocorrelation time.
The resulting posterior distributions are shown in Figure~\ref{fig:ttv_corner}.

\subsection{Validation and Confirmation}
\label{sec:confirmation}
\subsubsection{Statistical False Positive Analysis}
Using the \texttt{TLS} algorithm \citep{2019A&A...623A..39H}, we successfully detected two periodic signals within the detrended PDCSAP light curves. 
The derived orbital periods of 8.83414 and 11.06975 days indicate that the planet pair lies close to the 5:4 MMR. 

\begin{figure*}[ht!]
    \epsscale{0.7}
    \plotone{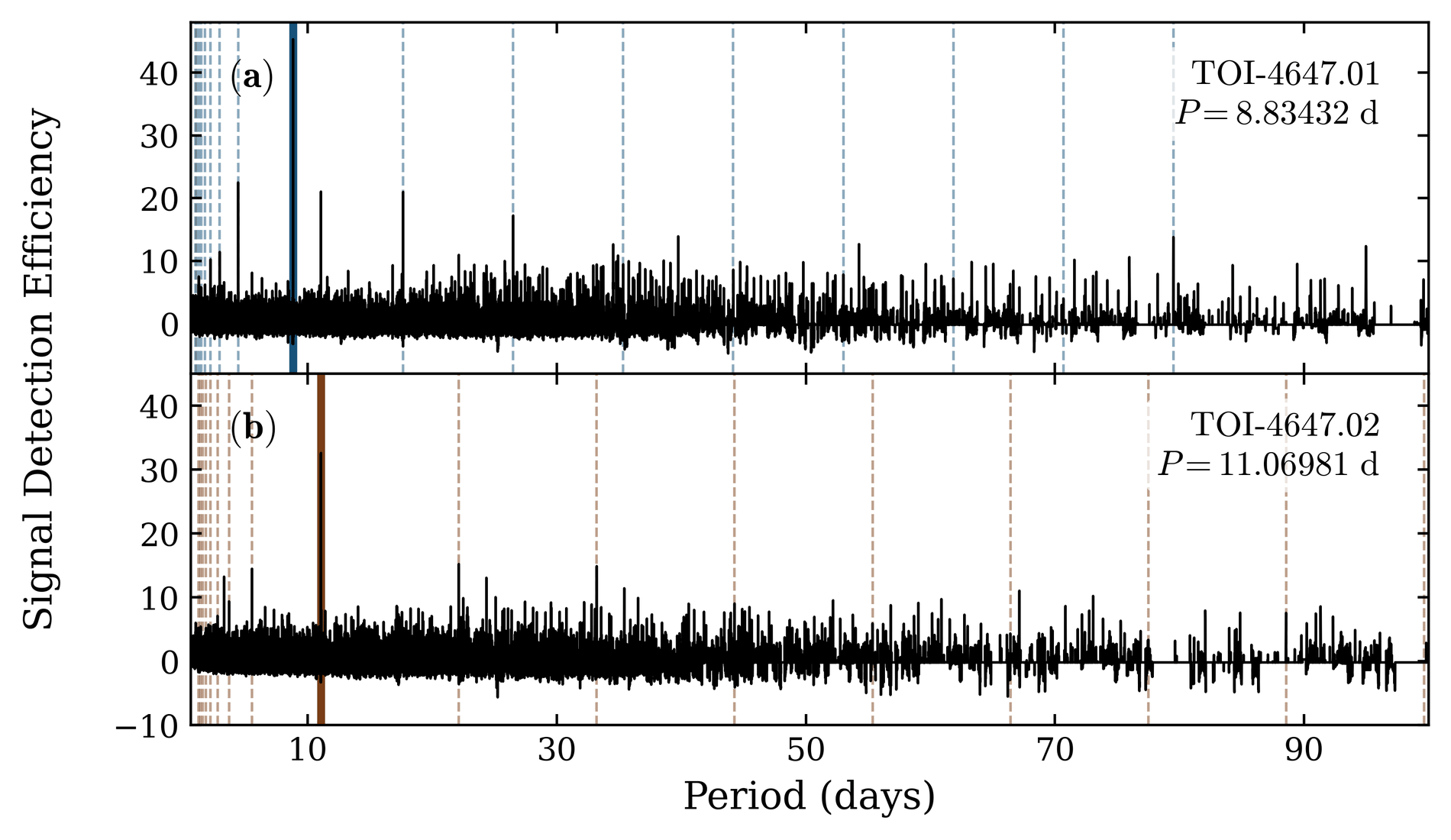}
\caption{The signal detection efficiency power diagram of \texttt{TLS} with detrended PDCSAP light curve of TOI-4647.
        $Upper$ is TOI-4647.01 (b). $Bottom$ is TOI-4647.02 (c).}
        \label{fig:SDE}
\end{figure*}

Both candidates exhibit a Signal Detection Efficiency (SDE) exceeding 30.0, denoting high statistical significance as shown in Figure \ref{fig:SDE}.
The \texttt{TLS} analysis yielded odd-even transit depth differences of $0.76\sigma$ and $0.88 \sigma$ for TOI-4647.01 and TOI-4647.02, respectively, 
suggesting that the signal is consistent with a planetary origin rather than an eclipsing binary (EB) scenario.
To further quantify the astrophysical false positive probability (FPP), we employed the Bayesian vetting tool \texttt{TRICERATOPS} \citep{2020ascl.soft02004G, 2021AJ....161...24G}. 
Using the phase-folded light curves and the Target Pixel Files (TPF) with SPOC-defined apertures, we calculated the FPP and the Nearby False Positive Probability (NFPP). 
We performed 20 independent iterations for each candidate and adopted the mean and standard deviation as final values.
The analysis yielded FPP$=0.88\pm{0.19}\%$ with NFPP$=0.0$ for TOI-4647.01 and FPP$=1.16\pm{0.24}\%$ with NFPP$=0.0$ for TOI-4647.02, respectively.
Both FPP values are well below the $1.5\%$ threshold typically required to designate a candidate as a "validated" planet \citep{2021AJ....161...24G}.

A detailed breakdown of the calculated astrophysical probabilities reveals that the transiting planet (TP) scenario orbiting the target star is the most likely configuration, with a likelihood exceeding $>75\%$ for both candidates.
The remaining probability is primarily attributable to other planet-bearing scenarios, such as a planet transiting the primary of an unresolved binary system (PTP) or a diluted transiting planet (DTP). 
In contrast, all eclipsing binary (EB) scenarios—including those involving background (BEB) or nearby stars (NEB)—are effectively ruled out, as their associated probabilities are negligible (typically $<10^{-10}$).

Furthermore, the probability that both signals are independent false positives is significantly diminished by the multiplicity boost effect, as systems with multiple candidates are statistically more likely to be of planetary origin \citep{lissauer2012almost, lissauer2014validation}. 
Although these statistical metrics categorize both candidates as validated planets, the non-negligible probabilities assigned to the PTP and DTP scenarios ($<25\%$) stem from the large pixel scale and spatial resolution limits of \textit{TESS}. 
However, these scenarios are assumed the signals are independent; a dynamical analysis can transcend these spatial ambiguities by proving a physical link between the candidates. 
To provide a definitive confirmation of the system's architecture, we performed an analysis of the transit timing variations, which provides a direct probe of their mutual gravitational interaction.

\subsubsection{Significance of TTV}

Once the best-fit transit templates were established, we obtained the individual transit mid-times ($T_c$) by fitting each event independently.
The resulting stack of detrended light curves for both candidates is illustrated in top panels of Figure \ref{fig:lightcurve_fit}. 

To determine whether the observed transit timings exhibit significant variations from a constant-period model, 
we first calculated the $O-C$ residuals relative to a best-fit linear ephemeris.
To ascertain if these deviations represent genuine dynamical signals or are simply products of stochastic noise, 
we conducted chi-square tests utilizing both the traditional $\chi^2$ and a modified  statistic $\chi'^2$ \citep{ford2011transit}.
The latter is particularly robust against outliers as it utilizes the median absolute deviation (MAD). 
The modified $\chi'^2$ statistic is defined as:

\begin{equation}
\chi'^2 \equiv \frac{\pi N_{TT} (MAD)^2}{2\sigma_{TT}^2},
\label{eq:corrected chi}
\end{equation}
where $N_{TT}$ is the number of measured transit times and $\sigma_{TT}$ is the median measurement uncertainty of transit times. 
$MAD$ is the median absolute deviation of the measured transit times from a linear ephemeris,

\begin{equation}
MAD \equiv median^{N_{TT}}_{i=1} (|O-C|).
\label{eq:MAD}
\end{equation}
 
For both TOI-4647.01 and TOI-4647.02, the high $\chi^2$ ($\chi\prime^2$) values and corresponding $p$-value ($<10^{-3}$) as list in Table \ref{tab:chi_test} strongly suggest that the dispersion of the $O-C$ data cannot be explained by random noise alone, 
confirming the presence of significant non-linear timing variations.

\subsubsection{Significance and Robustness of Anti-correlation}

In multi-planet systems, the detection of anti-correlated TTV signals serves as a strong signal for gravitational interactions between planets, as few astrophysical false positives 
(such as starspots or instrumental drifts) can mimic such a specific dynamical signature. 
For a pair of planets in the 1st-order MMR, any small changes of the semi-major axes perturbed by the other one, $\delta t_1$ and $\delta t_2$ must be anticorrelated and have relative amplitudes \citep{nesvorny2016dynamics, agol2017transit}:
\begin{equation}
    \frac{\delta t_1}{\delta t_2} = -\frac{m_2}{m_1}(\frac{P_1}{P_2})^{2/3},
    \label{eq:delta t}
\end{equation}
where $\delta t$ is the TTV amplitude, $m$ and $P$ are the mass and period of the planet. Subscripts 1 and 2 represent the inner and outer planets, respectively.
Thus, a qualitative inspection of the $O-C$ diagrams reveals a discernible anti-correlation between the two planets, providing initial evidence of their mutual gravitational interaction.

We calculated the weighted correlation coefficient $C$ \citep{ford2012transit}:
\begin{equation}
C=\frac{cov_{p, q}}{\sqrt{\left(cov_{p, p}+\left\langle\sigma_{p}^{2}\right\rangle\right)\left(cov_{q, q}+\left\langle\sigma_{q}^{2}\right\rangle\right)}},
\label{eq:correlation_coefficient}
\end{equation}
where $cov_{p,q}$ represents the weighted covariance between the observed flux $f_p$ and the model template $f_q$ and the weights $\omega_i$ are assigned based on the inverse-variance of the noise, 

\begin{equation}
cov_{p, q}=\frac{\sum_{i} w_{i}\left(f_{p}\left(t_{i}\right)-\left\langle f_{p}\right\rangle\right)\left(f_{q}\left(t_{i}\right)-\left\langle f_{q}\right\rangle\right)}{\sum_{i} w_{i}},
\label{eq:cov}
\end{equation}

\begin{equation}
w_{i}=\left(\sigma_{p}^{2}\left(t_{i}\right)+\sigma_{q}^{2}\left(t_{i}\right)\right)^{-1}.
\label{eq:weight}
\end{equation}
The weighted mean noise variance $\left\langle\sigma^{2}\right\rangle$ and $\left\langle f \right\rangle$ denote the weighted mean noise variance and weighted mean flux, respectively, 
\begin{equation}
\left\langle\sigma_{p}^{2}\right\rangle = \frac{\sum_{i} w_{i} \sigma_{p}^{2}\left(t_{i}\right)}{\sum_{i} w_{i}}, \qquad \left\langle f_{p}\right\rangle = \frac{\sum_{i} w_{i} f_{p}\left(t_{i}\right)}{\sum_{i} w_{i}}.
\label{eq:means}
\end{equation}

\begin{figure*}[ht!]
    \plotone{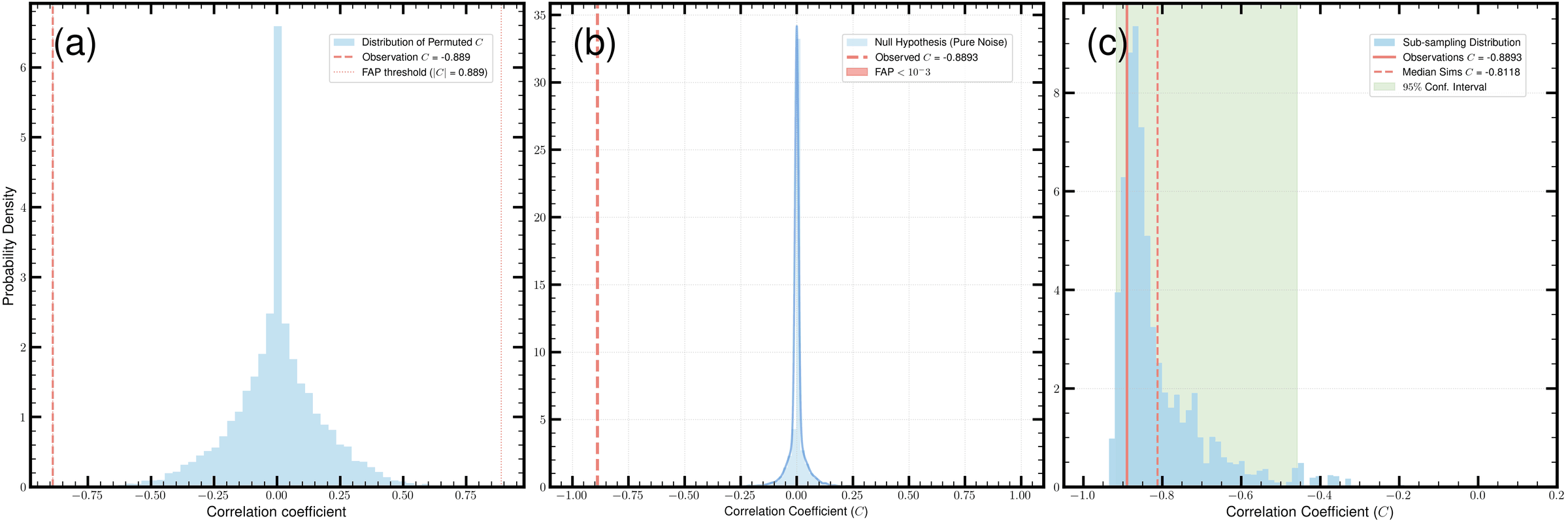}
    \caption{(a) The distribution of the Monte Carlo simulation for correlation coefficient $C$.
             (b) The correlation coefficient distribution of data points generated randomly using Gaussian noise corresponding the uncertainty.
             (c) Correlation coefficient distribution after randomly removing two data points.
            }
    \label{fig:C}
\end{figure*}

The measured correlation coefficient for the TOI-4647 system is $C=-0.887$, a highly characteristic value of a planet pair that lies in or near an MMR.
To determine the significance of the result, we performed a Monte Carlo simulation with $10^4$ iterations by randomly permuting the $O-C$ residuals, 
refitting $O-C$ to remove the secular trend after permuting data randomly.
This shuffling process yields a distribution of $C$ expected under the null hypothesis of no physical correlation. 
As shown in Figure \ref{fig:C} (a), the observed $C$ is far outside the random distribution, resulting in a false alarm probability FAP $<10^{-3}$.

Because of the relatively limited number of observed transits, we also performed a "stress test" to ensure that the anti-correlation was not driven by a few influential outliers. 
We accounted for measurement uncertainties by resampling each transit time from a Gaussian distribution centered on the observed $T_c$ with a width equal to its $1\sigma$ error. 
As shown in Figure \ref{fig:C} (b), most of the simulated data is collected at $C=0.0$. 
If the TTV signal is caused by white noise, the $C$ should be close to zero.
This noise sensitivity test yielded an FAP$<10^{-3}$ , further excluding the possibility that the signal is a fluke of timing errors.

Finally, we repeatedly removed two random data points from the $O-C$ series and recalculated $C$ for the $10^4$ iterations. 
The result, presented in Figure \ref{fig:C} (c), shows that the correlation coefficients remain concentrated below $-0.6$, with a consistent median value  $C_{sim,med}<-0.8$. 
This demonstrates that the anti-correlation signal is a robust feature of the system's dynamics.

\subsubsection{Upper Limit of Planetary Mass \label{sec:stability}}
Beyond statistical validation of transit signals, we conducted a dynamical stability analysis to further confirm TOI-4647.01 and TOI-4647.02. 
To verify the physical viability of the derived planetary architecture, we performed N-body simulations using the \texttt{REBOUND} package \citep{rein2012rebound}. 
Given the exceptionally compact configuration near the 5:4 MMR, we sought to determine the maximum permitted masses that sustain long-term orbital stability \citep{fabrycky2012transit}. 
The instability criteria was same as what the analysis of long-term stability of MCMC solutions did.
Additional instability criteria included an orbital eccentricity exceeding 0.99 or a semi-major axis beyond 10.0 AU. 
Since transit observations constrain the relative radii of the planets, we fixed the mass ratio between TOI-4647.01 and TOI-4647.02 using the empirical mass-radius relationship $M\propto R^{1.49}$ \citep{muller2024mass}.
We then performed N-body integrations across a mass grid for TOI-4647.01 to identify the stability threshold. The initial orbital phases and periods were set according to the observed transit mid-times, assuming coplanar and circular orbits for both planets. 
The search was conducted in two stages: an initial coarse grid with a resolution of $1.0 \, M_{\oplus}$, followed by a refined grid with a resolution of $0.01 \,M_{\oplus}$.

\begin{figure*}[ht!]
    \centering
    \plotone{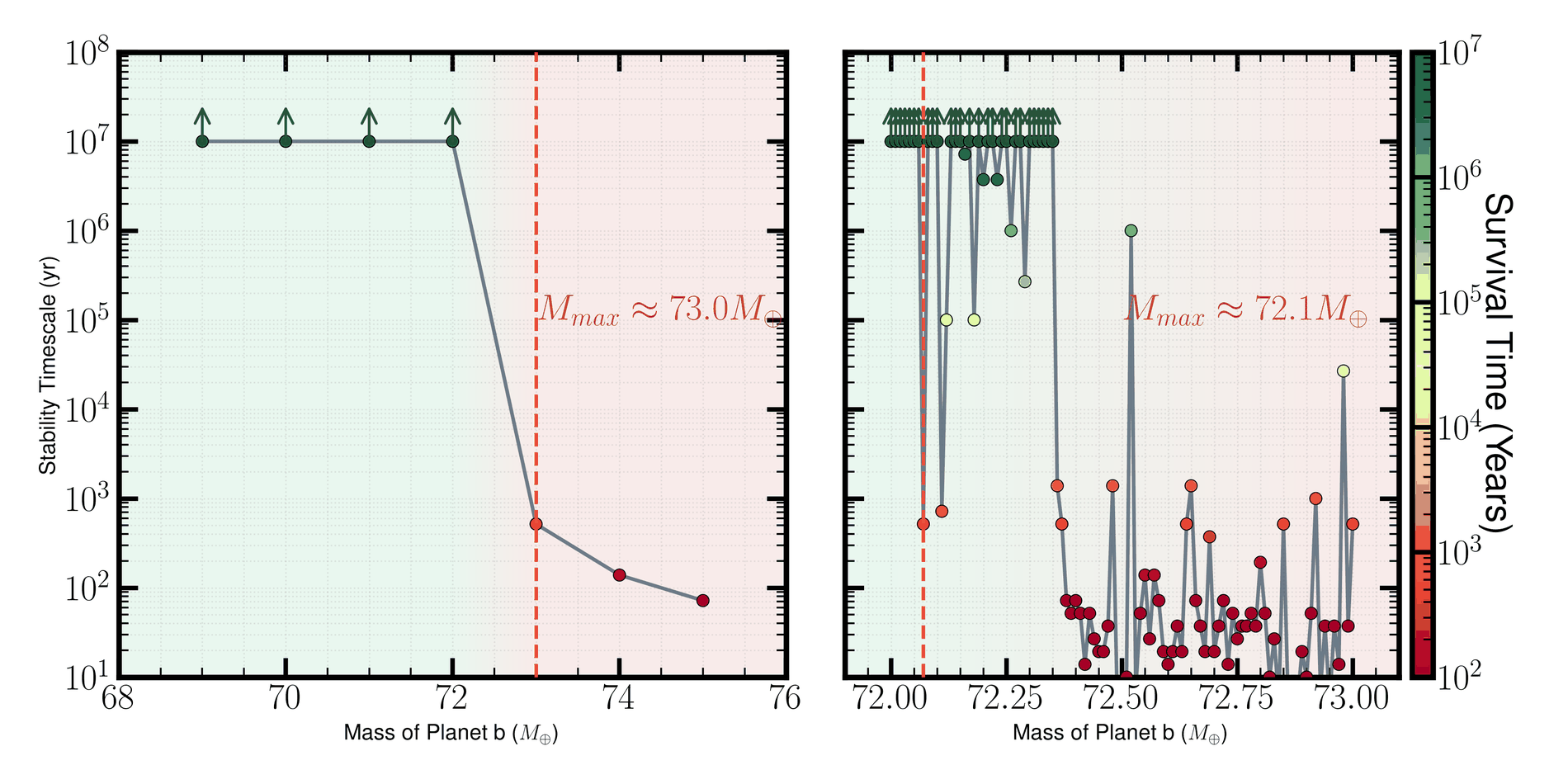}
    \caption{The upper planetary mass limit for system stability.
    $Left$ is the rough grid detection of unstable mass with unit of $1.0M_{\oplus}$.
    $Right$ is the dense grid detection of unstable mass with unit of $0.01M_{\oplus}$.}
    \label{fig:upper_mass}
\end{figure*}

The results of our stability stress tests reveal a sharp transition in the dynamical state of the system. 
As shown in Figure \ref{fig:upper_mass}, we determined that the maximum permitted masses for maintaining long-term stability are $72.35 \,M_{\oplus}$ for the inner planet and $66.34 \,M_{\oplus}$ for the outer planet.
Beyond these thresholds, the system becomes highly unstable, with survival time dropping sharply to fewer than $10^3$ periods due to strong gravitational perturbations and subsequent orbital crossings.
Compared to the posterior mass distributions derived from our TTV analysis, the substantial margin confirms that the TOI-4647 system lies in a deep well of dynamical stability. 
Furthermore, as these stability-limited masses remain well within the planetary regime, we can definitively rule out scenarios involving brown dwarfs or low-mass stellar companions, thereby confirming both candidates as planets from a dynamical perspective.

In summary, the combination of an exceptionally low FPP $<1.5\%$ , dynamical stability constraints that preclude stellar-mass companions, 
and the robust detection of highly significant, anti-correlated TTV signals provide compelling evidence of mutual gravitational perturbations between the two objects. 
Consequently, we designate the candidates TOI-4647.01 and TOI-4647.02 as confirmed planets TOI-4647 b and TOI-4647 c, respectively, lying in a near-resonant architecture.

\subsection{Comparison between Linear and TTV Models}
To quantitatively assess whether the observed timing variations necessitate a dynamical N-body model, we compared the best-fit model against a standard linear ephemeris (the null hypothesis). 

The linear model, which assumes constant orbital periods, yielded a Bayesian Information Criterion (BIC) of 219.45. 
In contrast, our 10-parameter dynamical TTV model achieved a significantly lower BIC of 47.83.
The resulting difference, $\Delta BIC = 171.62$, provides decisive evidence in favor of the dynamical model. 
According to the criteria, a $\Delta BIC>10$ is sufficient to reject the simpler model with high confidence \citep{schwarz1978estimating}. 
Our observed $\Delta BIC$ far exceeds this threshold, demonstrating that the substantial improvement in fit quality more than compensates for the penalty incurred by the additional six degrees of freedom.
And the $ln\mathcal{B}_{linear,ttv} = 85.81$, which is the corresponding logarithm of the Bayes factor \citep{kass1995bayes} between the two models.

The overwhelming statistical preference indicates that the $O-C$ deviations in the TOI-4647 system are not stochastic noise or instrumental artifacts, but are robustly captured by gravitational interactions between the two super-Earths. 
The fact that such a high $\Delta BIC$ is achieved with only 20 data points further underscores the high Signal-to-Noise Ratio (S/N) of the TTV signal and confirms the presence of strong dynamical coupling, 
consistent with the system's proximity to a 5:4 MMR.

\begin{deluxetable}{lcccc}[ht!]
\tablecaption{Statistical Significance of the TTV Signals for TOI-4647 \label{tab:chi_square}}
\label{tab:chi_test}
\tablewidth{0pt}
\tablehead{
\colhead{Planet} & \colhead{$\chi^2$} & \colhead{$p$} & \colhead{$\chi^2_{\rm mod}$} & \colhead{$p_{\rm mod}$}
}
\startdata
TOI-4647.01 (b) & 163.82 & $< 10^{-3}$   & 228.48 & $< 10^{-3}$   \\
TOI-4647.02 (c) & 43.66 &  $< 10^{-3}$   & 75.19 &  $< 10^{-3}$   \\
\enddata
\end{deluxetable}

\begin{figure*}[ht!]
    \plotone{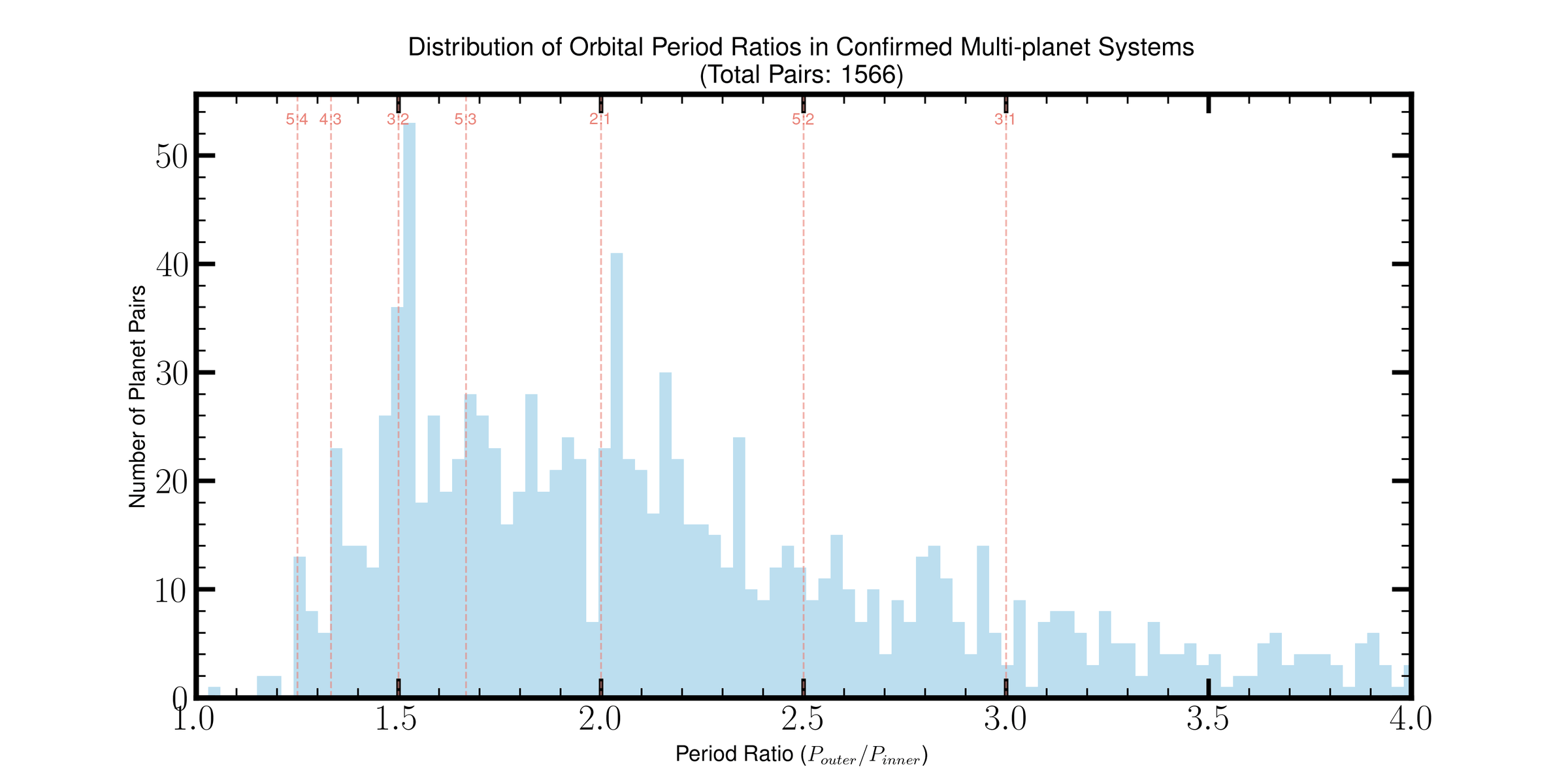}
    \caption{Distribution of confirmed planetary period ratios (only neighboring pairs are included). 
    \label{fig:res_distribution}}
\end{figure*}

\begin{figure*}[ht!]
    \plotone{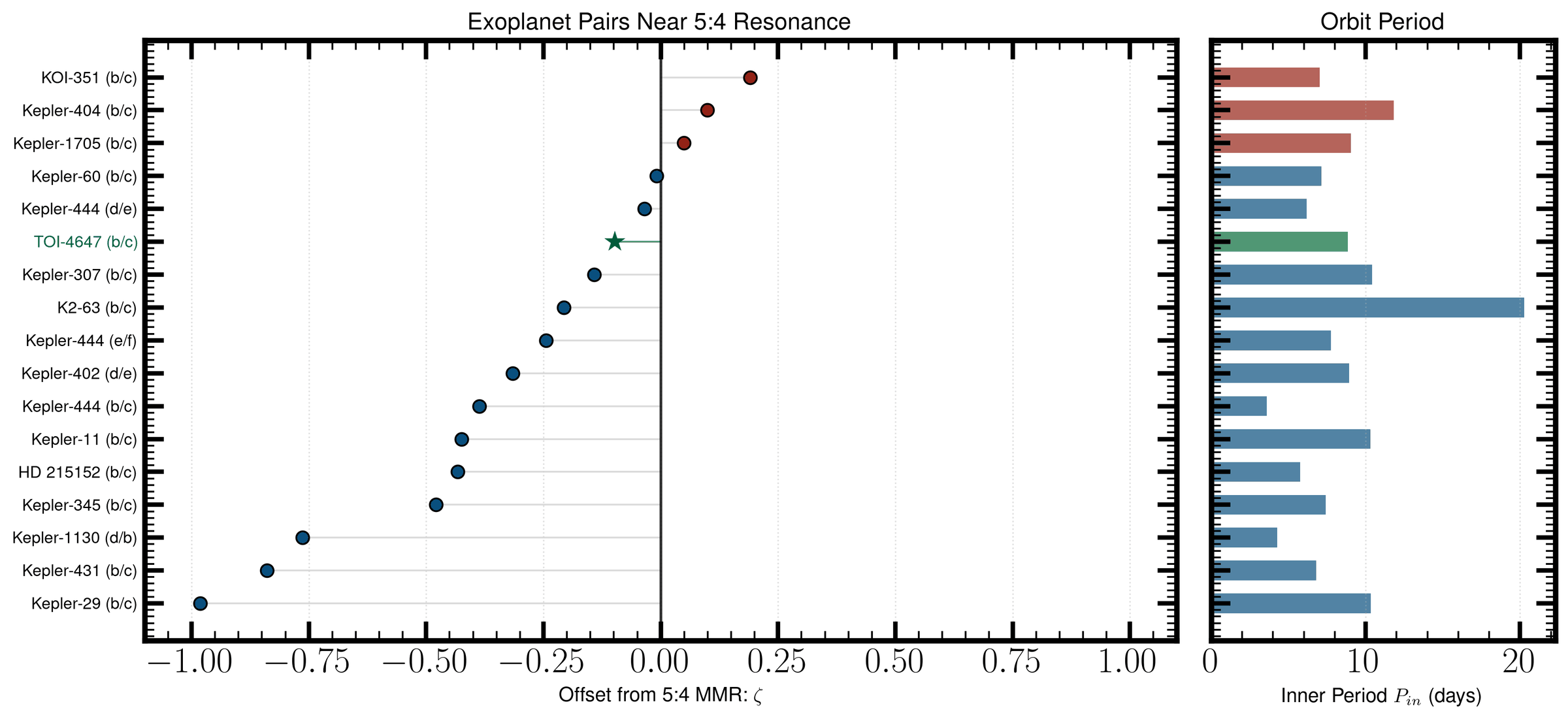}
    \caption{Confirmed 5:4 MMR systems and the research target TOI-4647. 
    The right subplot is the inner period of the system. 
    \label{fig:54res}}
\end{figure*}

\begin{figure*}[ht!]
    \epsscale{0.9}
    \plotone{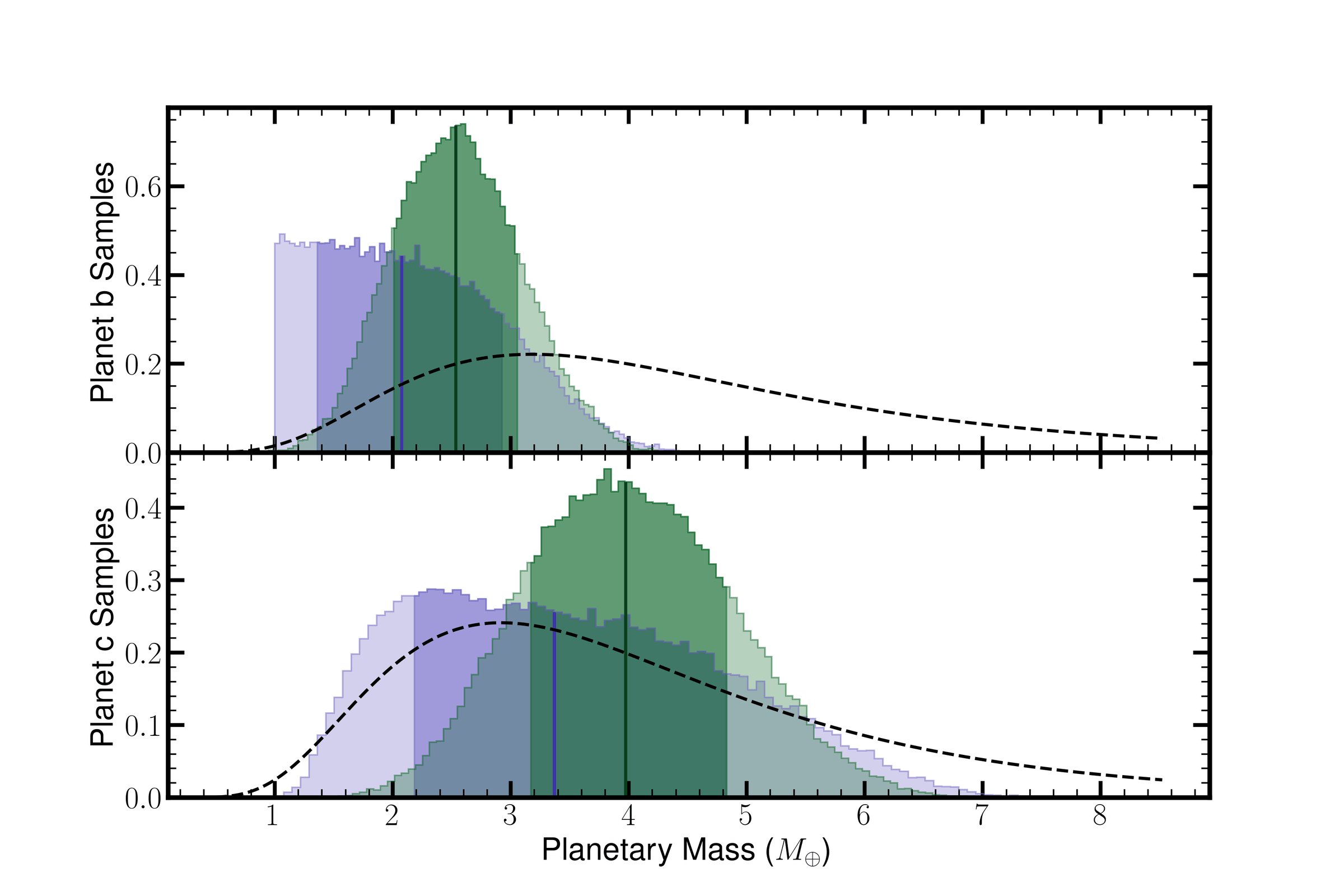}
    \caption{The panels display the probability density functions for the masses of Planet b (top) and Planet c (bottom) derived from TTV inversion. 
    The black dashed lines represent the analytical log-Gaussian priors assumed in the retrieval. 
    Two different prior cases are compared: a uniform prior (purple) and a log-Gaussian prior (green). 
    For each histogram, the light-shaded regions represent the full posterior samples, while the darker-shaded regions highlight the 68\% ($1\sigma$) credible intervals. 
    Vertical solid lines indicate the posterior medians.
    We can see that the posterior distribution corresponding to the uniform mass prior of planet b is truncated in the small mass region. 
    Below this bound, the TTVs can be fitted only along the mass--eccentricity degeneracy of near-resonant TTVs \citep{lithwick2012extracting,wu2013density,hadden2017kepler}; the likelihood then forms a long ridge towards zero mass, along which the MCMC chains do not converge.
    The lower bound of $1\,M_\oplus$ is motivated physically. 
    Lower masses would imply bulk densities below $\approx0.3$\,g\,cm$^{-3}$ and H/He envelopes that photoevaporation would remove within $\lesssim100$\,Myr \citep{lopez2012thermal,owen2017evaporation}. 
    They would also leave the tidal evolution of the pair short of the observed offset $\Delta$ within the age of the system \citep{batygin2013dissipative,delisle2014tidal}.
    }
    \label{fig:mass_distribution}
\end{figure*}

\begin{figure*}[ht!]
    \epsscale{0.9}
    \plotone{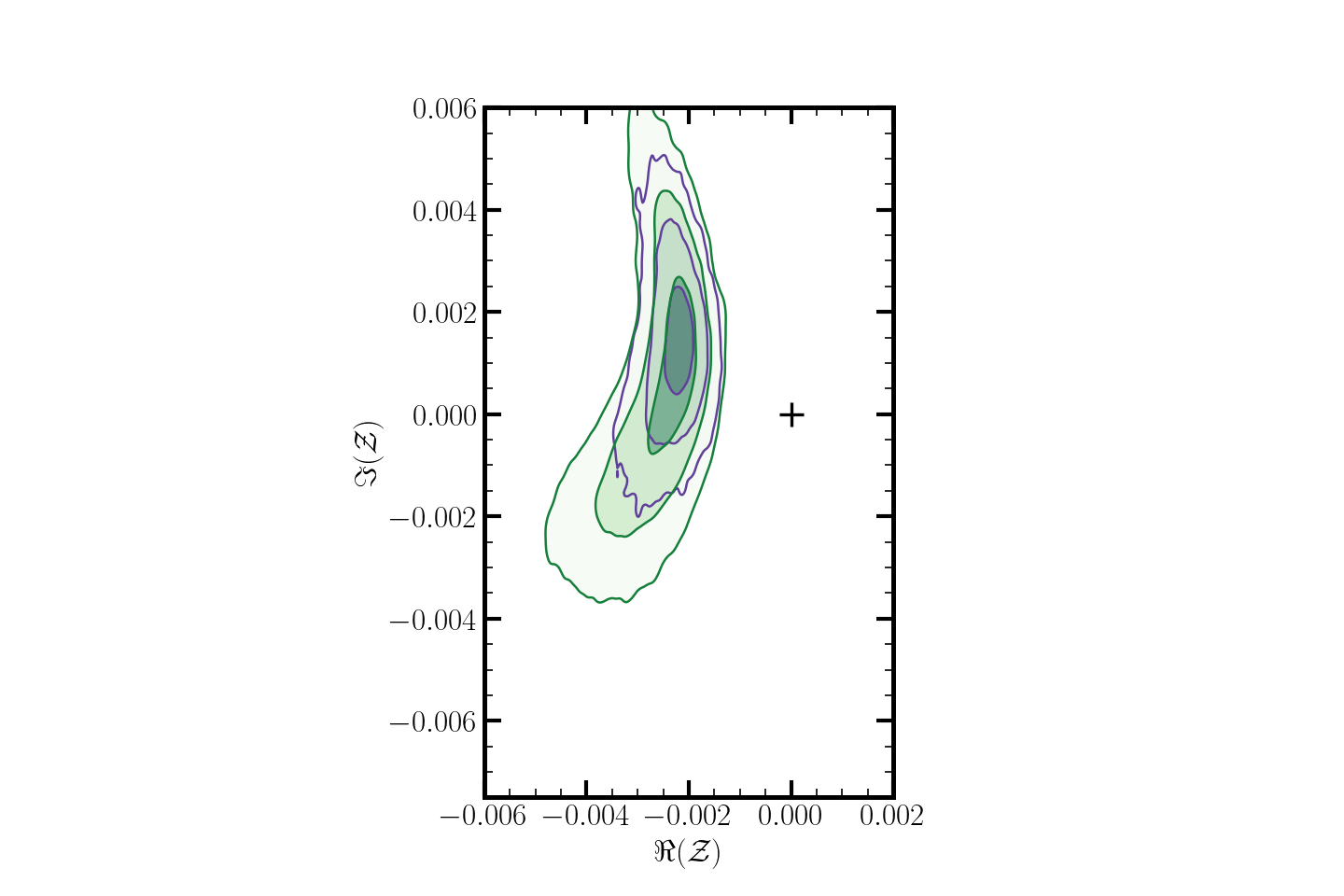}
    \caption{The distribution of the free combined eccentricity $\mathcal{Z}^{\rm free}$ (Equation~(\ref{eq:complex_Z})). 
    Green is logarithmic Gaussian mass prior and Purple is uniform mass prior.
    Contour lines represent $1\sigma, 2\sigma, 3\sigma$ level.
    }
    \label{fig:complex_Z}
\end{figure*}

\begin{figure}[ht!]
    \epsscale{1.0}
    \plotone{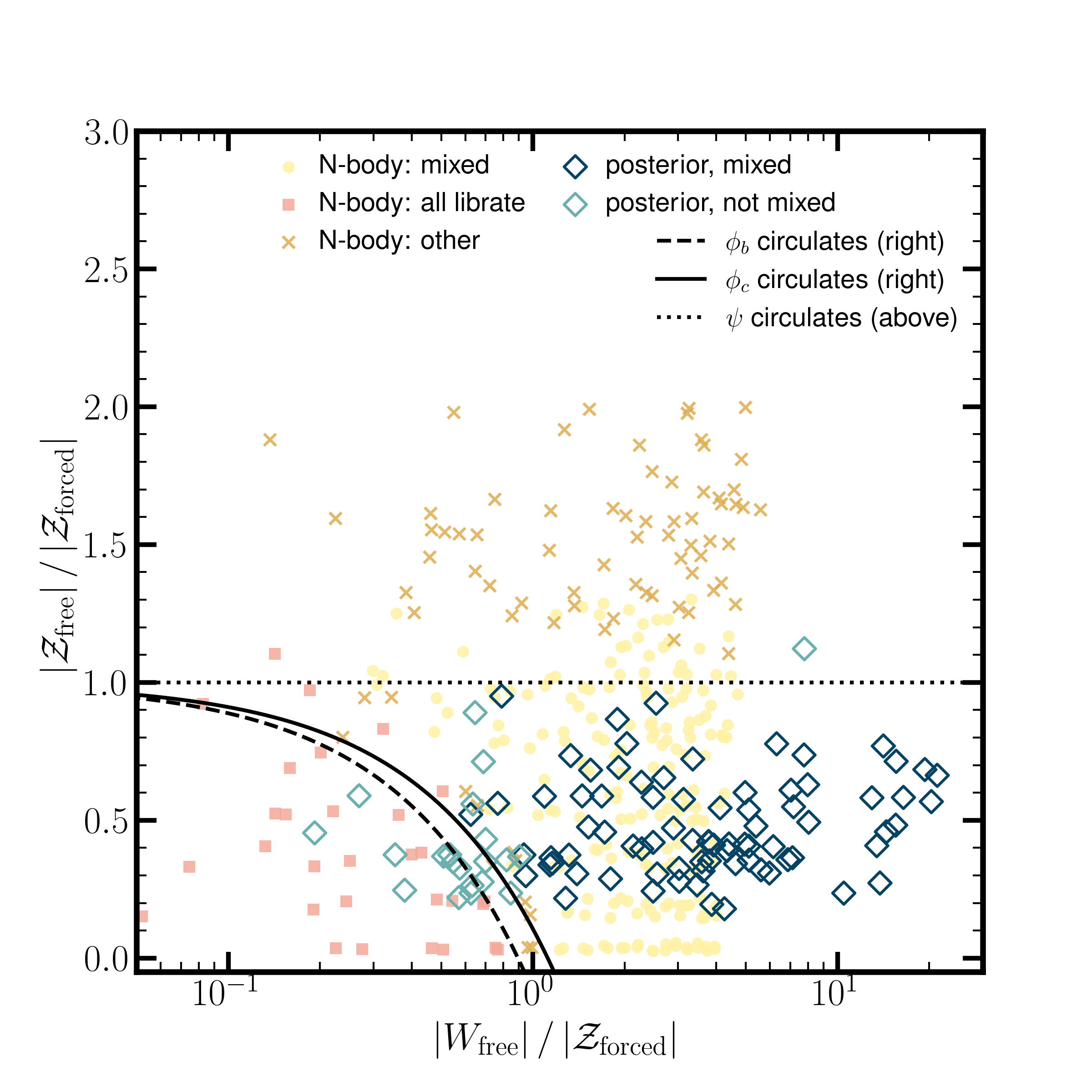}
    \caption{Test of the criteria of Equations~(\ref{eq:free_forced}) and (\ref{eq:mixed_criteria}) with short N-body integrations.
    Each integration starts from the tidally damped configuration at the observed offset ($\Delta=0.248\%$; all angles librating, $\Delta\varpi\approx\pi$), to which free parts $W^{\rm free}$ and $\mathcal{Z}^{\rm free}$ are added with amplitudes of 0--4 (in steps of 0.25) and 0--1.6 (in steps of 0.2) times $|\mathcal{Z}^{\rm forced}|$, respectively, each with two random phases, giving 306 integrations.
    The integrations include general relativity but no tides.
    Each run is classified over a 40-yr window as mixed ($\psi$ librates while $\phi_b$ and $\phi_c$ circulate), all librating, or other (filled symbols), and is plotted at the free parts $|W^{\rm free}|$ and $|\mathcal{Z}^{\rm free}|$ measured in that window, both normalized by its $|\mathcal{Z}^{\rm forced}|$.
    Open diamonds show the free and forced eccentricities of the 100 posterior N-body runs, divided by whether they show the mixed state.
    The dashed and solid curves are the boundaries of Equation~(\ref{eq:mixed_criteria}), to the right of which $\phi_b$ and $\phi_c$ circulate, respectively, and $\psi$ circulates above the dotted line $|\mathcal{Z}^{\rm free}|=|\mathcal{Z}^{\rm forced}|$ (Equation~(\ref{eq:free_forced})).}
    \label{fig:nbody_map}
\end{figure}

\begin{figure*}[ht!]
    \epsscale{0.6}
    \plotone{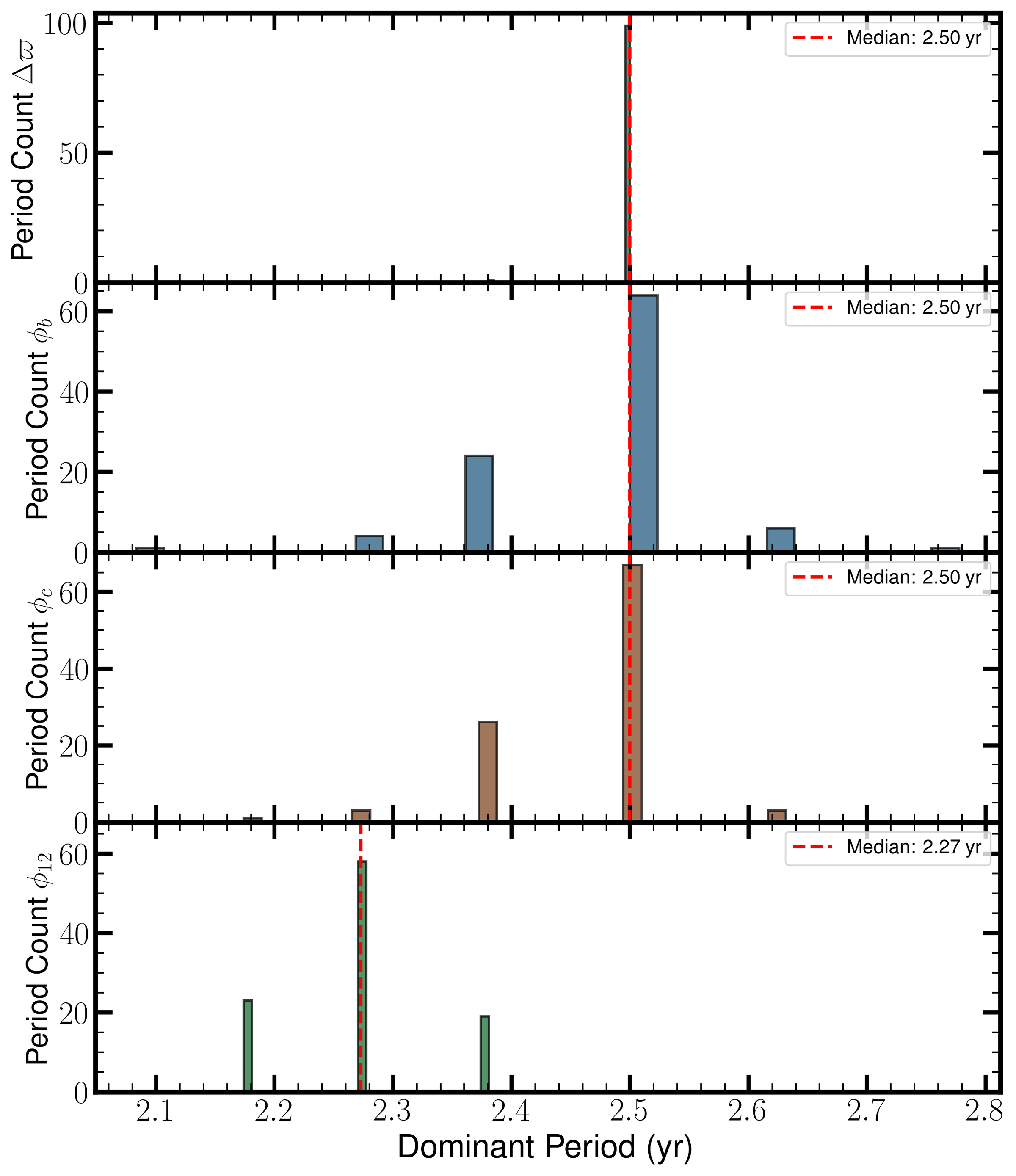}
    \caption{The distribution of resonant angles periods in 100 posterior samples for TOI-4647.
    }
    \label{fig:periods_histogram}
\end{figure*}

\begin{figure*}[ht!]
    \epsscale{0.6}
    \centering
    \plotone{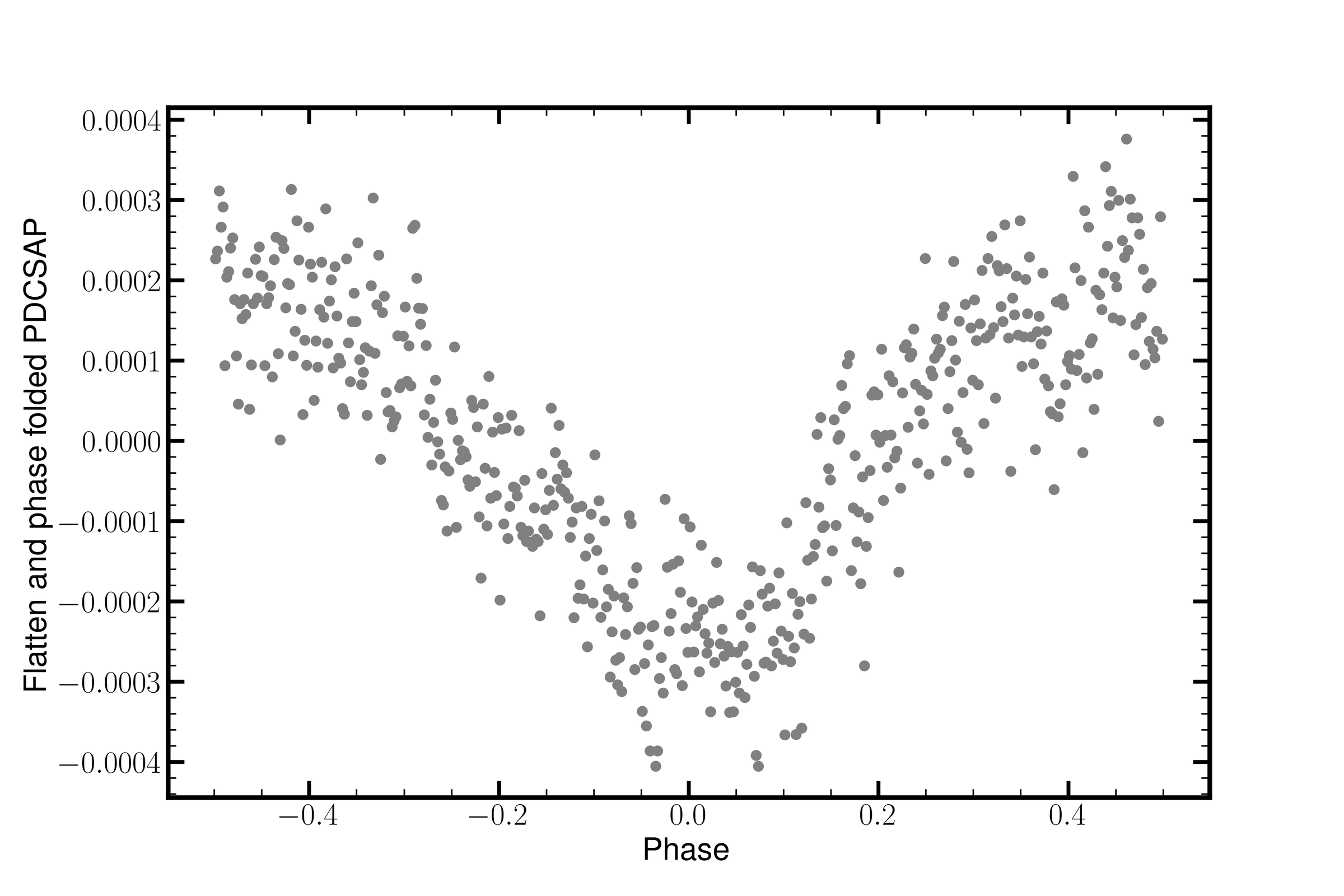}
    \caption{The phase folded flatten PDCSAP with period of $6.1175$ d derived from concatenated sectors dataset.
    Gray dots represent the flatten PDCSAP data with bin width of 0.002.}
    \label{fig:stellar_period}
\end{figure*}

\clearpage
\bibliographystyle{aasjournalv7}
\bibliography{references} 

\end{document}